\documentclass[aps,prd,onecolumn,superscriptaddress,nofootinbib,floatfix,preprintnumbers]{revtex4-2}

\usepackage[T1]{fontenc}
\usepackage{lmodern}
\usepackage[utf8]{inputenc}
\usepackage{amsmath,amssymb}
\usepackage{graphicx}
\usepackage[labelformat=simple]{subcaption}

\usepackage{booktabs}
\usepackage{csquotes}
\usepackage{siunitx}
\DeclareSIUnit\solarmass{\ensuremath{M_\odot}}
\DeclareSIUnit\parsec{pc}
\DeclareSIUnit\year{yr}
\usepackage{physics}
\AtBeginDocument{\RenewCommandCopy\qty\SI}
\usepackage[colorlinks=true,linkcolor=blue,citecolor=blue,urlcolor=blue]{hyperref}

\newcommand{\ii}{\mathrm{i}}
\newcommand{\Mpl}{M_\mathrm{P}}
\newcommand{\I}{\mathrm{I}}
\newcommand{\re}{\operatorname{Re}}
\newcommand{\im}{\operatorname{Im}}

\usepackage{xcolor}
\begin{document}
	\preprint{YITP-26-198, RESCEU-41/26, IPMU26-0046}
	
	\title{Quasinormal modes and quasi-bound states of a Schwarzschild black hole\\
		in the Minimal Theory of Massive Gravity}
	
	\author{Antonio De Felice}
	\email{{antonio.defelice}@{yukawa.kyoto-u.ac.jp}}
	\affiliation{Center for Gravitational Physics and Quantum Information, Yukawa Institute for Theoretical Physics, Kyoto University, 606-8502, Kyoto, Japan}
	
	\author{Shinji Mukohyama}
	\email{shinji.mukohyama@resceu.s.u-tokyo.ac.jp}
	\affiliation{Research Center for the Early Universe (RESCEU), Graduate School of Science, The University of Tokyo, Hongo 7-3-1, Bunkyo-ku, Tokyo 113-0033, Japan}    
	\affiliation{Center for Gravitational Physics and Quantum Information, Yukawa Institute for Theoretical Physics, Kyoto University, 606-8502, Kyoto, Japan}
	\affiliation{Kavli Institute for the Physics and Mathematics of the Universe (WPI), The University of Tokyo Institutes for Advanced Study (UTIAS), The University of Tokyo, Kashiwa, Chiba 277-8583, Japan}
	
	\author{Hugo Roussille}
	\email{roussille@thphys.uni-heidelberg.de}
	\affiliation{Institute for Theoretical Physics, Heidelberg University, Philosophenweg 16, 69120 Heidelberg, Germany}
	
	\date{\today}
	
	\begin{abstract}
		We study axial perturbations with $\ell\geq2$ of the Schwarzschild solution on the self-accelerating branch of the Minimal Theory of Massive Gravity. The reduced equations couple a propagating tensor mode to an instantaneous sector, which requires a boundary condition at infinity in addition to horizon regularity and the radiative condition. We exclude the independent algebraic $r^{-\ell}$ tail of the instantaneous field, construct the frequency-domain boundary problem and distinguish its quasinormal modes from spatially decaying quasi-bound states. We find that a Schwarzschild-connected quasinormal frequency can enter the upper half-plane on a spatially growing sheet without becoming a physical instability. In contrast, the growing quasi-bound states which we find on the retarded decaying branch have positive imaginary part, establishing linear mode instability of the specified exterior problem. Furthermore, their small-mass spectrum has a complex hydrogen-like parameter and a leading growth rate proportional to the cube of the tensor mass in horizon units. We derive the corresponding general-relativistic construction in Painlev\'e--Gullstrand coordinates and explain the singular nature of the quasi-bound-state limit. We discuss the implications of these instabilities for constraining the effective tensor mass using primordial and astrophysical black holes, taking into account both the growth timescale and the spatial extent of the unstable modes.
	\end{abstract}
	
	\maketitle
	
	\section*{Introduction}
	\label{sec:intro}

	The past ten years have seen the dawn of observational gravitational-wave (GW) astronomy. As demonstrated by the observing runs of the existing GW detectors~\cite{LIGOScientific:2016aoc,LIGOScientific:2026wfs,LIGOScientific:2026oim}, the strong-field regime of gravity can now be probed experimentally through the GWs emitted by coalescing compact objects such as black holes (BHs) and neutron stars. Of the three phases of the signal (inspiral, merger and ringdown), the last one is described by perturbations of the remnant BH. The response of a BH to perturbations is encapsulated in its quasinormal mode (QNM) spectrum~\cite{Nollert:1999ji,Berti:2009kk}. Extracting this spectrum from the ringdown signal, a procedure known as \enquote{black hole spectroscopy}, therefore provides a strong test of General Relativity (GR), and is progressing rapidly~\cite{Berti:2025hly,LIGOScientific:2025wao}. For this reason, it is important to compute the QNM spectra of BHs in alternative theories of gravity~\cite{Berti:2015itd,Blazquez-Salcedo:2016enn,Cardoso:2019mqo,McManus:2019ulj,Roussille:2022vfa,Pierini:2023btw,Franchini:2023eda}.
	
	Among alternative theories, massive gravity, in which the graviton acquires a mass, has been studied since 1939. Part of its motivation is cosmological: a graviton mass of the order of the present Hubble rate weakens gravity on the largest scales and allows for self-accelerating cosmological solutions, which provide an alternative to a cosmological constant~\cite{deRham:2014zqa}. Constructing a consistent theory is however nontrivial. The linear massive spin-2 theory of Fierz and Pauli~\cite{Fierz:1939ix} exhibits the van Dam--Veltman--Zakharov discontinuity \cite{vanDam:1970vg,Zakharov:1970cc}, while generic nonlinear completions contain the additional Boulware--Deser mode~\cite{Boulware:1972yco}. The de Rham--Gabadadze--Tolley (dRGT) interaction \cite{deRham:2010ik,deRham:2010kj}, together with the constraint analysis of Hassan and Rosen~\cite{Hassan:2011hr,Hassan:2011zd}, does not contain this extra ghost mode (see Refs.~\cite{Hinterbichler:2011tt,deRham:2014zqa} for reviews). The stability of cosmological solutions remains a separate requirement, and nonlinear instabilities of homogeneous and isotropic backgrounds provide an important motivation for alternative constructions \cite{DeFelice:2012mx}.
	
	Breaking Lorentz invariance offers another route to massive gravity \cite{Rubakov:2004eb,Dubovsky:2004sg}. The Minimal Theory of Massive Gravity (MTMG) implements this possibility nonlinearly, using constraints to retain only two propagating tensor degrees of freedom \cite{DeFelice:2015hla,DeFelice:2015moy}. On its self-accelerating cosmological branch, scalar and vector perturbations have the GR behavior, whereas tensor perturbations acquire an effective mass~\cite{DeFelice:2015moy}. On the normal branch, the background coincides with that of GR, but the graviton mass modifies the growth of matter perturbations, which can improve the fit to redshift-space distortion data~\cite{DeFelice:2016ufg}. The corresponding minimal construction has also been extended to bigravity \cite{DeFelice:2020ecp}. The effective tensor mass, which depends on the background and interaction parameters, must be distinguished from the bare mass scale of the action. Both this distinction and the assumptions underlying observations are important when interpreting graviton-mass constraints~\cite{deRham:2016nuf,LIGOScientific:2026fcf}.
	
	Massive-field waveforms contain information beyond the usual BH ringing. In particular, the mass threshold introduces an additional analytic structure in the BH perturbation problem and permits quasi-bound states (QBS), which decay at spatial infinity~\cite{Detweiler:1980uk,Dolan:2012yt,Brito:2015oca}, and whose stability need not be inferred from the QNMs continuously connected to GR. Studies of Fierz--Pauli massive gravity have identified strong resonant ringings~\cite{Decanini:2014kha} and their suppression in complete waveforms by QBS excitation and the evanescent character of some partial modes~\cite{Decanini:2016ifm}. The excitation of QNMs and QBS by plunging particles has been analyzed for massive scalar and spin-2 fields~\cite{Decanini:2015yba,OuldElHadj:2024psw}.	In constrained theories one must additionally specify the instantaneous sector: generalized instantaneous, or \enquote{shadowy}, modes occur in related theories~\cite{DeFelice:2018ewo}, and their boundary conditions are relevant to BH perturbations in minimal bigravity~\cite{Minamitsuji:2023lvi,Minamitsuji:2024kuo}. An analogous underdetermination arises in dRGT gravity, where the linear perturbations of the Schwarzschild--de Sitter solution contain an arbitrary function of the spacetime coordinates~\cite{Kodama:2013rea}.
	
	The axial QNMs of Schwarzschild in MTMG were studied in~\cite{Roussille:2024xwr}, using a first-order formulation and an asymptotic analysis of the perturbation equations \cite{Langlois:2021xzq,Roussille:2022vfa,Roussille:2023sdr}. That analysis was restricted to the QNMs connected to the GR ones, and found no instability. Here we extend the spectral description to include the QBS and the strongly damped branches, for multipoles $\ell\geq2$, and show that this conclusion does not hold for the QBS. The instantaneous sector requires an additional boundary condition at infinity, which the exterior equations do not fix~\cite{DeFelice:2018ewo,DeFelice:2021hps,Minamitsuji:2023lvi,Minamitsuji:2024kuo}: we require that it carries no independent algebraic multipole field, i.e.\ no $r^{-\ell}$ tail. Within this exterior boundary problem, we find growing QBS on the spatially decaying branch selected by the retarded Laplace problem, so that the Schwarzschild solution is linearly unstable. Note that this behavior may indicate that the Schwarzschild solution is not the only black hole solution in MTMG, and that Schwarzschild black holes tend to evolve to another type of black hole. This contrasts with massive scalar, vector and Fierz--Pauli spin-2 fields, whose QBS decay around a Schwarzschild black hole and grow only around rotating ones, through superradiance~\cite{Detweiler:1980uk,Rosa:2011my,Brito:2013wya,Brito:2015oca}. In massive gravity, the only instability of the Schwarzschild solution identified so far, to our knowledge, is the $\ell=0$ monopole mode~\cite{Babichev:2013una,Brito:2013wya}. In MTMG, the growing QBS are distinct from upper-half-plane continuations of the Schwarzschild-connected QNMs on a spatially growing sheet, which turn out not to be physical growing eigenmodes of the same problem. The small-mass QBS spectrum is hydrogen-like with a complex limiting parameter and a cubic growth rate. We discuss the resulting \emph{conditional} sensitivity to the effective tensor mass for primordial and astrophysical BHs, including a quantitative check of the spatial extent over which the isolated background must remain adequate. Rotating backgrounds, the dipole sector and the nonlinear endpoint are outside the scope of the present analysis.
	
	The paper is organized as follows. Section~\ref{sec:model} specifies the theory and the Schwarzschild background. Section~\ref{sec:pert} derives the axial equations and defines the boundary and analytic-continuation prescriptions. Section~\ref{sec:results} presents the mode families and their physical interpretation and the conditional mass sensitivities. Appendix~\ref{app:tables} collects numerical data, and Appendix~\ref{app:GR} gives the corresponding GR initial-value and Green-function construction in Painlevé--Gullstrand (PG) coordinates. Appendix~\ref{app:spectral-domain} supplies the explicit reduced resolvent, analytic-domain argument and matched small-mass problem.
	
	\section{Black holes in MTMG}
	\label{sec:model}
	
	In this section, we provide a brief description of the Minimal Theory of Massive Gravity, as it was constructed in~\cite{DeFelice:2015hla, DeFelice:2015moy}. The main motivation of MTMG is to construct a theory of massive gravity in which only two degrees of freedom propagate, in contrast with dRGT gravity in which five degrees of freedom are present~\cite{deRham:2010kj}. An important feature of MTMG will be the \textit{mimicking lemma}, which states that any GR solution that can be written with flat constant-time surfaces is a solution of the self-accelerating branch of MTMG~\cite{DeFelice:2018vza}. This will allow us to build a mimicker Schwarzschild black hole in MTMG. We emphasize that this mimicking lemma does not say anything about the uniqueness of the constructed solution: other black-hole solutions, without flat constant-time slices, may exist in MTMG.
	
	\subsection{Lagrangian description of MTMG}
	\label{sec:lagrangian}
	
	The Minimal Theory of Massive Gravity, as a theory of massive gravity, is built using the physical metric $g_{\mu\nu}$ along with a non-dynamical fiducial metric which allows one to construct mass terms for $g_{\mu\nu}$ by contraction. This metric is dubbed $f_{\mu\nu}$ here. Furthermore, in order to remove the supplementary degrees of freedom, Lagrange multipliers $\{\lambda,\lambda^i\}$ must be introduced as well. These multipliers implement constraints that remove all polarizations but the two tensors.
	
	The action of MTMG reads
	\begin{equation}\label{eq:action}
		S = \frac{\Mpl^2}{2}\int \dd^4x\sqrt{-g}\,R
		- \frac{\Mpl^2 m_g^2}{2}\int\dd^4x\sqrt{-g}\,\mathcal{W} + S_\mathrm{m}[\Psi_\mathrm{m};g]\,,
	\end{equation}
	where $\Mpl$ is the reduced Planck mass, $m_g$ is an additional mass scale, and $S_\mathrm{m}$ a minimally coupled matter action. We have introduced the potential $\mathcal{W}$, which is constructed by making use of an Arnowitt--Deser--Misner (ADM) decomposition of the physical metric, namely
	\begin{equation}
		\dd s^2 = -N^2\dd t^2 + \gamma_{ij}\left(\dd x^i + N^i\dd t\right)\left(\dd x^j + N^j\dd t\right)\,,
		\label{eq:ADM-physical}
	\end{equation}
	and of the fiducial metric, which has no shift:
	\begin{equation}
		f_{\mu\nu}\dd x^\mu\dd x^\nu = -\tilde N^2\dd t^2 + \tilde\gamma_{ij}\dd x^i\dd x^j\,.
	\end{equation}
	In order to write the full expression of $\mathcal{W}$, one then needs several tensors linked to this decomposition: the square-root matrix $\mathfrak{K}^i{}_j$ and the extrinsic curvatures $K^i{}_j$ of the physical metric and $\tilde\zeta^i{}_j$ of the fiducial metric. These tensors are defined by
	\begin{align}
		\mathfrak{K}^i{}_k\mathfrak{K}^k{}_j &= \gamma^{ik}\tilde\gamma_{kj} \,,\\
		K^i{}_j &= \gamma^{ik}(\partial_t\gamma_{kj} - 2\mathcal{D}_{(k}N_{j)})/(2N) \,,\\
		\tilde\zeta^i{}_j &= \tilde\gamma^{ik}\partial_t\tilde\gamma_{kj}/(2\tilde N) \,,
	\end{align}
	where $\gamma^{ij}$ and $\tilde{\gamma}^{ij}$ are inverse to the spatial metrics $\gamma_{ij}$ and $\tilde{\gamma}_{ij}$, $\mathcal{D}$ is the covariant derivative associated with $\gamma_{ij}$ and parentheses denote symmetrization. One then constructs three combinations:
	\begin{equation}
		\mathcal{E} = \sum_{n=0}^{3}c_n e_{3-n}(\mathfrak{K})\,,\qquad
		\tilde{\mathcal{E}} = \sum_{n=1}^{4}c_n e_{4-n}(\mathfrak{K})\,,\qquad
		\hat{\mathcal{E}} = \sum_{n=2}^{4}c_n e_{5-n}(\mathfrak{K})\,,
	\end{equation}
	where $e_n$ are the three-dimensional symmetric polynomials and $c_n$ are constants defining the theory (one of which can be absorbed in the scale $m_g$). Finally, defining the derivatives
	\begin{equation}
		\tilde{\mathcal F}^i{}_j = \pdv{\tilde{\mathcal E}}{\mathfrak{K}^j{}_i} \qq{and} \hat{\mathcal F}^i{}_j = \pdv{\hat{\mathcal E}}{\mathfrak{K}^j{}_i} \,, 
	\end{equation}
	the potential can be written as
	\begin{align}\label{eq:W}
		\mathcal{W} ={}& \frac{\tilde N}{N}\,\mathcal{E} + \tilde{\mathcal{E}}
		+ \frac{\tilde N\lambda}{N}\left(\hat{\mathcal F}^i{}_j\tilde\zeta^j{}_i
		- \tilde{\mathcal E}\tilde\zeta^i{}_i + \tilde{\mathcal F}^i{}_jK^j{}_i\right)\nonumber\\
		&+ \frac{\tilde N}{N}\,\tilde{\mathcal F}^i{}_j\mathcal{D}_i\lambda^j
		- \frac{m_g^2\tilde N^2\lambda^2}{4N^2}\left(\tilde{\mathcal F}^i{}_j
		- \frac{\tilde{\mathcal F}^k{}_k}{2}\delta^i{}_j\right)\tilde{\mathcal F}^j{}_i\,.
	\end{align}
	This uniquely defines MTMG. Its preferred-foliation structure breaks Lorentz invariance in the gravitational sector while retaining spatial covariance; using ADM variables alone would not break Lorentz invariance.
	
	The theory admits two branches of homogeneous and isotropic cosmologies, just as dRGT does. In the \emph{self-accelerating} branch, on which we focus, the ratio $X\equiv a_f/a$ of the fiducial and physical scale factors is a constant fixed by
	\begin{equation}\label{eq:SA}
		c_1X^2 + 2c_2X + c_3 = 0\,.
	\end{equation}
	The background expansion is then that of $\Lambda$CDM with an effective cosmological constant
	\begin{equation}
		\Lambda_\mathrm{eff} = \frac{m_g^2}{2}\left(c_4 + 2c_3X + c_2X^2\right) \,.
	\end{equation}
	On this cosmological branch, scalar and vector perturbations behave as in GR. The principal kinetic and gradient terms of the tensor modes have the GR light cone, while their nonzero mass makes finite-frequency wave propagation dispersive. The effective tensor mass is
	\begin{equation}\label{eq:mu}
		\mu^2 = \frac{m_g^2}{2}\,X\left(c_1X + c_2\right)\left(\frac{\tilde N}{N} - X\right).
	\end{equation}
	We take $\mu^2>0$ in order to avoid tachyonic instabilities.
	
	\subsection{Schwarzschild solution}
	\label{sec:background}
	
	By the mimicking lemma of~\cite{DeFelice:2018vza}, any GR solution admitting flat constant-time slices is a solution of the self-accelerating branch, with $\Lambda_\mathrm{eff}$ as a cosmological constant. We set $\Lambda_\mathrm{eff} = 0$, which together with Eq.~\eqref{eq:SA} fixes
	\begin{equation}
		c_3 = -c_1X^2 - 2c_2X\,,\qquad c_4 = 2c_1X^3 + 3c_2X^2\,.
	\end{equation}
	It is important to note that the breaking of Lorentz symmetry means that two black hole spacetimes related by a time diffeomorphism, while describing the same physical setup in GR, are no longer equivalent in MTMG.
	
	We can use this lemma to obtain a Schwarzschild black hole solution in MTMG, using the fact that this spacetime has flat constant-time slices in PG coordinates. Indeed, in this coordinate system, the line element for a Schwarzschild black hole of mass $M$ is
	\begin{equation}\label{eq:PG}
		\dd s^2 = -\dd t^2 + \left(\dd r + \sqrt{\frac{r_s}{r}}\,\dd t\right)^2 + r^2\dd\Omega^2\,,
	\end{equation}
	where we introduced the horizon $r_s = 2M$. We can recognize from~\eqref{eq:ADM-physical} the following expressions for the ADM quantities:
	\begin{equation}
		N=1\,,\qquad N^r = \sqrt{r_s/r} \,,\qquad \gamma_{ij} \dd{x}^i\dd{x}^j = \dd{r}^2 + r^2 \dd{\Omega}^2 \,.
	\end{equation}
	The fiducial sector and the multipliers are given by
	\begin{equation}\label{eq:fid}
		\tilde N = \text{const}\,,\qquad
		\tilde\gamma_{ij}\dd x^i\dd x^j = X^2\left(\dd r^2 + r^2\dd\Omega^2\right),\qquad
		\lambda = \lambda^i = 0\,.
	\end{equation}
	These expressions are required for the PG slicing to be a solution of the self-accelerating branch by the mimicking lemma~\cite{DeFelice:2018vza}: the fiducial spatial metric is proportional to the flat metric of the slices, and the multipliers vanish. We note that the PG time $t$ is also the Killing time of the background, so the frequencies defined below are the ones measured by a static observer at infinity. Furthermore, the coordinates are regular on the future horizon $r = r_s$.
	
	\section{Axial perturbations}
	\label{sec:pert}
	
	In this section, we consider axial perturbations to the metric in its ADM form~\eqref{eq:ADM-physical}. By decomposing the perturbations into spherical harmonics, following seminal works by Regge and Wheeler~\cite{Regge:1957td}, we write the quadratic Lagrangian depending on three radial functions that parametrize the perturbations. Solving the constraints, we recover a single fourth-order equation that generalizes the Regge--Wheeler equation in GR.
	
	\subsection{Perturbed action}
	\label{sec:action2}
	
	In order to parametrize the metric perturbations, we use the result by Regge and Wheeler~\cite{Regge:1957td}. Since the background is static and spherically symmetric, the perturbations can be decomposed into multipoles $\ell\geq2$. Furthermore, at the linear level, even and odd parity perturbations do not mix: in this work, we focus only on odd parity perturbations, called \enquote{axial perturbations} in the following. We define $L\equiv\ell(\ell+1)$ and make use of the spherical harmonics $Y_{\ell m}$. Spherical symmetry makes the radial equations independent of $m$. In the displayed angular ansatz we take the representative $m=0$; the general-$m$ form uses the full odd vector and tensor harmonics and gives the same radial system. The axial (odd) sector contains three metric perturbations and one multiplier, since the lapse and the multiplier $\lambda$ are not perturbed in this sector:
	\begin{align}
		\delta N_i\,\dd x^i &= Q_{\ell m}(t,r)\,\sin\theta\,\partial_\theta Y_{\ell m}\,\dd\varphi\,,\nonumber\\
		\delta\gamma_{ij}\,\dd x^i\dd x^j &= 2W_{\ell m}(t,r)\sin\theta\,\partial_\theta Y_{\ell m}\,\dd r\,\dd\varphi
		+ U_{\ell m}(t,r)\sin\theta\left(\partial_\theta^2 - \cot\theta\,\partial_\theta\right)Y_{\ell m}\,\dd\theta\,\dd\varphi\,,\label{eq:pert}\\
		\delta\lambda^i\partial_i &= \frac{\lambda_{V, \ell m}(t,r)}{\sin\theta}\,\partial_\theta Y_{\ell m}\;\partial_\varphi\,.\nonumber
	\end{align}
	In the following, since perturbations with different $\ell$ and $m$ do not mix, we drop the $(\ell, m)$ indices of the functions $Q$, $W$, $U$ and $\lambda_V$. One can note that in the notation of~\cite{Regge:1957td}, $Q$, $W$ and $U$ are $h_0$, $h_1$ and $h_2$. It is convenient to define
	\begin{equation}
		\xi \equiv \frac{m_g^2}{2}\,\tilde N X\left(c_1X + c_2\right),
	\end{equation}
	so that $\mu^2 = \xi\,(1 - X/\tilde N)$. Expanding the action~\eqref{eq:action} to second order and integrating over the angles, we find, up to an overall positive constant:
	\begin{align}
		\frac{\mathcal{L}}{\Mpl^2L} ={}& 2\xi\lambda_V\left(\frac{rW}{2} + \frac{r^2W'}{4} - \frac{(L-2)U}{8}\right)
		+ \frac{(L-2)\dot U^2}{16r^2} + \frac{\dot W^2}{4} + \frac{Q'^2}{4}\nonumber\\
		&+ \frac{L-2}{4}\left(\frac{\sqrt{r_s}\,W}{r^{5/2}} - \frac{\sqrt{r_s}\,U'}{2r^{5/2}} - \frac{Q}{r^2}\right)\dot U
		+ \left(\frac{Q}{r} - \frac{Q'}{2}\right)\dot W\nonumber\\
		&- \frac{(L-2)(r-r_s)U'^2}{16r^3}
		+ \frac{L-2}{4}\left(\frac{(r-r_s)W}{r^3} + \frac{\sqrt{r_s}\,Q}{r^{5/2}}\right)U'
		- \frac{L-2}{2}\left(\frac{(r-r_s)W}{r^4} + \frac{\sqrt{r_s}\,Q}{r^{7/2}}\right)U\nonumber\\
		&+ \frac{(L-2)(4r - 8r_s - 2\mu^2r^3)U^2}{32r^5}
		- \frac{\mu^2r^3 + (L-2)(r-r_s)}{4r^3}\,W^2 - \frac{(L-2)\sqrt{r_s}\,QW}{2r^{5/2}} + \frac{LQ^2}{4r^2}\,,
		\label{eq:L2}
	\end{align}
	where dots and primes denote $\partial_t$ and $\partial_r$. The parameters of the theory enter only through $\xi$ and $\mu^2$. For $\xi = \mu = 0$ one recovers the axial Lagrangian of GR in PG coordinates. Our goal is to obtain a master equation for a single variable from this multi-field Lagrangian.
	
	Let us first integrate the constraints. The multiplier $\lambda_V$ enforces
	\begin{equation}\label{eq:constraint}
		\frac{rW}{2} + \frac{r^2W'}{4} - \frac{(L-2)U}{8} = 0\,,\qquad\text{i.e.}\qquad
		U = \frac{2}{L-2}\,\partial_r\!\left(r^2W\right),
	\end{equation}
	so that $U$, which would be pure gauge in GR, is fixed by $W$. To solve the remaining equations, we introduce the combinations
	\begin{equation}\label{eq:GI}
		Q^\I = Q - \frac{\dot U}{2}\,,\qquad W^\I = W - \frac{U'}{2} + \frac{U}{r}\,,\qquad
		\lambda_V^\I = \lambda_V + \frac{\mu^2U}{2\xi r^2}\,,
	\end{equation}
	where $Q^\I$ and $W^\I$ are gauge invariant in GR~\cite{Regge:1957td}. The equation of motion of $Q$ becomes
	\begin{equation}\label{eq:EQ}
		\left(\partial_r^2-\frac{L}{r^2}\right)Q^\I = \partial_t\!\left(W^{\I\prime}+\frac{2W^\I}{r}\right)
		- \frac{(L-2)\sqrt{r_s}}{r^{5/2}}\,W^\I\,,
	\end{equation}
	and a combination of the equations of $W$, $Q$ and of the $r$-derivative of that of $U$, which eliminates $Q^{\I\prime\prime}$ and $\lambda_V^{\I\prime}$, gives
	\begin{align}
		&\bigg[-\partial_t^2 + 2\sqrt{\frac{r_s}{r}}\,\partial_t\partial_r + \frac{r-r_s}{r}\,\partial_r^2
		- \frac{\sqrt{r_s}}{2r^{3/2}}\,\partial_t + \frac{4r_s-2r}{r^2}\,\partial_r\nonumber\\
		&\quad- \frac{\mu^2r^3 + (L-2)r + 4r_s}{r^3}\bigg]W^\I
		= \frac{3\sqrt{r_s}}{r^{3/2}}\,Q^{\I\prime} - \frac{15\sqrt{r_s}}{4r^{5/2}}\,Q^\I\,.
		\label{eq:EW}
	\end{align}
	Equations~\eqref{eq:EQ} and~\eqref{eq:EW} form a closed system for $(W^\I,Q^\I)$, which depends on the theory only through $\mu^2$. The other two equations do not feed back into it. Indeed, the equation of $U$ determines $\lambda_V^\I$ algebraically:
	\begin{equation}
		\xi\lambda_V^\I = \frac{\dot Q^\I}{r^2} - \frac{\sqrt{r_s}\,Q^{\I\prime}}{r^{5/2}}
		+ \frac{\sqrt{r_s}\,Q^\I}{2r^{7/2}} - \frac{\sqrt{r_s}\,\dot W^\I}{r^{5/2}}
		+ \frac{(r_s-r)W^{\I\prime}}{r^3} - \frac{r_sW^\I}{r^4}\,,
		\label{eq:lambdaI}
	\end{equation}
	and the constraint~\eqref{eq:constraint}, rewritten with Eq.~\eqref{eq:GI}, is an elliptic equation for $U$ sourced by $W^\I$:
	\begin{equation}\label{eq:Uelliptic}
		U'' - \frac{L}{r^2}\,U = -2W^{\I\prime} - \frac{4}{r}\,W^\I\,.
	\end{equation}
	No time derivative of $Q^\I$ appears in Eq.~\eqref{eq:EQ}: at each time, $Q^\I$ is determined by $W^\I$ and $\partial_tW^\I$, together with a spatial boundary prescription, through the elliptic operator $\partial_r^2 - L/r^2$. This instantaneous propagation on the PG slices is characteristic of the \enquote{shadowy mode} that was found in U-DHOST theories~\cite{DeFelice:2018ewo}.
	
	We can now obtain a closed equation. Taking the $r$-derivative of Eq.~\eqref{eq:EW} and combining it with Eqs.~\eqref{eq:EQ} and~\eqref{eq:EW}, one can express $Q^\I$ in terms of $W^\I$ and its derivatives. Substituting back gives a single equation for $W^\I$, of fourth order in $r$ and second order in $t$:
	\begin{align}
		\ddot W^{\I\prime\prime} ={}& \frac{2\sqrt{r_s}}{\sqrt r}\,\dot W^{\I\prime\prime\prime}
		+ \frac{r-r_s}{r}\,W^{\I\prime\prime\prime\prime} - \frac{5}{r}\,\ddot W^{\I\prime}
		+ \frac{9\sqrt{r_s}}{2r^{3/2}}\,\dot W^{\I\prime\prime}
		+ \frac{3r+r_s}{r^2}\,W^{\I\prime\prime\prime}
		+ \frac{4L-15}{4r^2}\,\ddot W^\I\nonumber\\
		&- \frac{(8L+21)\sqrt{r_s}}{4r^{5/2}}\,\dot W^{\I\prime}
		+ \frac{(L+3)\sqrt{r_s}}{2r^{7/2}}\,\dot W^\I
		+ \left[\frac{(r_s-2r)L}{r^3} - \frac{4\mu^2r^3 + r + 3r_s}{4r^3}\right]W^{\I\prime\prime}\nonumber\\
		&+ \left[\frac{(r-r_s)L}{r^4} + \frac{r - 6r_s - 10\mu^2r^3}{2r^4}\right]W^{\I\prime}
		+ \left[\frac{L^2}{r^4} + \frac{(4\mu^2r^3 - 7r - 5r_s)L}{4r^5}
		- \frac{15\mu^2r^3 + 2r - 30r_s}{4r^5}\right]W^\I\,.
		\label{eq:closed}
	\end{align}
	For large $r$ it reduces to $\ddot W^{\I\prime\prime} \simeq W^{\I\prime\prime\prime\prime} - \mu^2W^{\I\prime\prime}$, i.e.\ to the dispersion relation $k^2(\omega^2 - k^2 - \mu^2) = 0$: a massive wave and non-propagating ($k = 0$) solutions.
	
	The GR limit of~\eqref{eq:closed} is non-trivial, as we can guess from the fact that this equation is of order 4 but only of order 2 in GR. At $\mu = 0$, Eqs.~\eqref{eq:EQ} and~\eqref{eq:EW} remain consequences of the GR equations for the gauge-invariant fields. In genuine GR, with the mass and multiplier terms removed before variation, the right-hand side of Eq.~\eqref{eq:lambdaI} must also vanish: this is an additional first-order constraint on $(W^\I,Q^\I)$. It reduces the system to the single master variable $\chi\propto r\,(\dot W^\I - Q^{\I\prime} + 2Q^\I/r)$, which obeys the Regge--Wheeler equation written in PG coordinates. After the change of time
	\begin{equation}
		t = T + 2\sqrt{r_sr} - r_s\ln\left[(\sqrt{r/r_s}+1)/(\sqrt{r/r_s}-1)\right]
	\end{equation}
	to Schwarzschild time and the introduction of the tortoise coordinate, it takes the usual form
	\begin{equation}
		-\partial_T^2\chi + \partial_{r_*}^2\chi - \left(1-\frac{r_s}{r}\right)\left(\frac{L}{r^2} - \frac{3r_s}{r^3}\right)\chi = 0 \,.
		\label{eq:closed-GR}
	\end{equation}
	In MTMG, instead,~\eqref{eq:lambdaI} only determines the multiplier, and the system keeps two non-propagating solutions in addition to the wave. They are associated with the homogeneous solutions $r^{\ell+1}$ and $r^{-\ell}$ of the elliptic operator acting on $Q^\I$. With the radiative condition and the condition of no independent algebraic tail specified below, the generic nonzero-frequency sector at $\mu=0$ reduces to the GR master problem, as derived in Appendix~\ref{app:GR-massless-domain}. This does not identify all instantaneous domains, or the singular small-mass QBS limit, with GR.
	
	\subsection{Resolution method}
	\label{sec:method}
	
	Our aim is to study the dynamics of perturbations to a Schwarzschild BH in MTMG. This boils down to studying solutions to~\eqref{eq:closed}. In genuine GR, after imposing the GR constraints, the radiative sector is governed by Eq.~\eqref{eq:closed-GR}; its dynamics is obtained from the Green's function of the Laplace transform of the initial-value problem. Leaver showed that this function contains three contributions: the quasinormal modes, a branch cut along the negative imaginary axis, which produces the late-time tail, and a high-frequency part~\cite{Leaver:1986gd}. Nollert and Schmidt defined the quasinormal modes as the poles of this Green's function~\cite{Nollert:1992ifk}. Andersson studied the three contributions in detail, and showed that the mode sum converges only after a certain time~\cite{Andersson:1996cm}. Ching et al.\ related the tail to the asymptotic behavior of the potential~\cite{Ching:1994bd}, and reviewed the conditions under which quasinormal modes form a complete set~\cite{Ching:1998mxl}. These questions are reviewed in Refs.~\cite{Nollert:1999ji,Berti:2009kk}.
	
	In this section, we adapt this analysis to the case of MTMG. For practicality, we express quantities in units of $r_s = 2M$:
	\begin{equation}
		\rho = \frac{r}{r_s}\,,\qquad \tau = \frac{t}{r_s}\,,\qquad \Omega = r_s\omega\,.
	\end{equation}
	Furthermore, we use the coupled equations~\eqref{eq:EQ} and~\eqref{eq:EW} instead of the fourth-order equation~\eqref{eq:closed}. These formulations are equivalent.
	
	The main new feature is the presence of two sheets for the frequency surface. This is a consequence of the graviton mass, which enters the far-field dispersion relation
	\begin{equation}
		k = \pm\sqrt{\Omega^2 - (r_s \mu)^2} \,,
	\end{equation}
	where $k$ is the radial wavenumber in units of $1/r_s$, so that waves behave as $e^{\ii(k\rho-\Omega \tau)}$ far from the black hole. The two determinations of $k$ lead to a frequency surface with two sheets (Sec.~\ref{sec:sheets}), on which quasinormal modes and quasi-bound states are defined. This is not the full picture, however, since the branch cuts already present in GR can also appear here. While studies of massive fields on BHs have been numerous, in particular in the context of superradiance~\cite{Damour:1976kh,Zouros:1979iw,Detweiler:1980uk,Furuhashi:2004jk,Ohashi:2004wr,Konoplya:2004wg,Rosa:2011my,Dolan:2012yt,Brito:2013wya,Brito:2015oca,Brito:2020lup}, a systematic treatment of these modes as being defined on the two sheets of $k$ was given in~\cite{Decanini:2015yba}. In the following, we explain how each family of modes is defined and contributes to the time-domain evolution.
	
	The analogous initial-value construction in GR is given in Appendix~\ref{app:GR}.
	
	\subsubsection{Content of the time evolution}
	\label{sec:content}
	
	Let us consider initial data for $W^\I$ and $\partial_t W^\I$ on the PG slice $t=0$, for example with compact support in the open exterior. Then, the initial $Q^\I$ is not freely prescribed: it is obtained from Eq.~\eqref{eq:EQ} with the spatial inverse specified below. The natural frequency-domain description of this problem is the Laplace transform
	\begin{equation}\label{eq:laplace}
		\widehat{W}^\I(\Omega, \rho) = \int_0^\infty \dd \tau\, e^{\ii\Omega \tau} W^\I(\tau, \rho)\,,\qquad \widehat{Q}^\I(\Omega, \rho) = \int_0^\infty \dd \tau\, e^{\ii\Omega \tau} Q^\I(\tau,\rho)\,.
	\end{equation}
	Assuming the evolution is of exponential order $\gamma$, these integrals converge for $\im\Omega>\gamma$. We choose the inversion line above this bound and above zero. Spatial boundedness and the additional instantaneous-sector prescription below define the boundary domain; they are distinct from the condition for Laplace inversion. The perturbation is recovered from
	\begin{equation}\label{eq:invlaplace}
		W^\I(\tau,\rho) = \frac{1}{2\pi}\int_{\ii c-\infty}^{\ii c+\infty}\dd\Omega\, e^{-\ii\Omega \tau} \widehat{W}^\I(\Omega, \rho)\,,\qquad Q^\I(\tau,\rho) = \frac{1}{2\pi}\int_{\ii c-\infty}^{\ii c+\infty}\dd\Omega\, e^{-\ii\Omega \tau} \widehat{Q}^\I(\Omega, \rho) \,,
	\end{equation}
	taken along a horizontal \enquote{inversion line} $\im\Omega = c$, with $c$ larger than the growth rate $\gamma$. Where analytic continuation and the large-frequency estimates permit a contour deformation, the response can be expressed through pole residues, integrals around cuts and the remaining arc contribution. The general strategy parallels the GR construction~\cite{Nollert:1999ji}, but its application here also requires choosing a closure for the instantaneous sector.
	
	Let us find the boundary conditions that allow for this bounded behavior of $\widehat{W}^\I$ and $\widehat{Q}^\I$. For the homogeneous frequency-domain equations the replacement is $\partial_\tau\to-\ii\Omega$. For the initial-value problem one must also retain $\widehat{\partial_\tau W^\I}=-W^\I(0,\rho)-\ii\Omega\widehat{W}^\I$ and $\widehat{\partial_\tau^2 W^\I}=-\big(\partial_\tau W^\I\big)(0,\rho)+\ii\Omega W^\I(0,\rho)-\Omega^2\widehat{W}^\I$. The transformed fields therefore satisfy a first-order system of the form
	\begin{equation}\label{eq:firstorder}
		\partial_\rho Z = A(\Omega, \rho)\,Z + F(\Omega, \rho)\,,
	\end{equation}
	where $Z=(\widehat{W}^\I,\partial_\rho\widehat{W}^\I,\widehat{Q}^\I,\partial_\rho\widehat{Q}^\I)^T$ and the source $F$ contains the initial-data terms just displayed. The explicit matrix and source in dimensionless time are given in Appendix~\ref{app:spectral-domain}. The four radial components reflect two second-order radial equations, not four propagating degrees of freedom. Any solution of Eq.~\eqref{eq:firstorder} is the sum of a particular solution and of a combination $\sum_i c_iZ_i$ of four independent solutions of the homogeneous system: in the following, we find which homogeneous endpoint solutions are admissible in the initial Laplace half-plane, $\im\Omega>\gamma$, chosen sufficiently high in the upper half-plane. Hereafter, we omit the hat denoting the Laplace transform whenever no confusion can arise.
	
	We start with the horizon. The coefficient of $W^{\I\prime\prime}$ in~\eqref{eq:EW} vanishes at $\rho = 1$, a regular singular point where the exponents of $W^\I$ are $0$ and $2\ii\Omega-1$. The solution $(\rho-1)^{2\ii\Omega-1}$ describes waves emerging from the horizon, which are singular on the future horizon. Its modulus $(\rho-1)^{-2\im\Omega-1}$ diverges at the horizon for $\im\Omega>-1/2$, in particular wherever the transform converges, so that it is excluded. The remaining solutions are regular at the future horizon and include the ingoing radiative solution and constrained solutions; they should not all be interpreted as independent ingoing waves. At generic frequency they form a three-dimensional space parametrized by $(W^\I,Q^\I,\partial_\rho Q^\I)$ at $\rho=1$. At exceptional Frobenius frequencies this prescription is defined by analytic continuation from the initial Laplace domain.
	
	At large $\rho$ and fixed $k\ne0$, the propagating solutions behave as
	\begin{align}
		W^\I,\;Q^\I &\propto e^{S(\rho)}\left[1 + O(\rho^{-1/2})\right],\qquad
		S = \ii k\rho + 2\ii\Omega\sqrt\rho + \left(1 + \ii\,\frac{2\Omega^2 - (r_s\mu)^2}{2k}\right)\ln\rho\,,
		\label{eq:asympt}
	\end{align}
	with
	\begin{equation}
		k^2 = \Omega^2 - (r_s\mu)^2
		\label{eq:k}
	\end{equation}
	and $Q^\I/W^\I\to-\Omega/k$, as seen in~\cite{Roussille:2024xwr}. The term $2\ii\Omega\sqrt\rho$ is the difference between the PG and Schwarzschild times. The two signs of $k$ give an outgoing and an incoming wave. When $\im\Omega$ is large, $k\simeq\pm\Omega$, and only the solution with $\im k>0$ is bounded: the transform selects the outgoing wave $e^{\ii k\rho}$ with $\im k>0$ and excludes the incoming one, which grows exponentially. The two non-propagating solutions behave as $Q^\I\propto\rho^{\ell+1}$ and $\rho^{-\ell}$. The first is unbounded. The second is bounded, but keeping it would leave three horizon-admissible and two infinity-admissible solutions in a four-dimensional solution space, so boundedness alone would not select a discrete spectrum. An additional condition is therefore needed, which the exterior equations do not provide.
	
	Such instantaneous, or shadowy, modes obey elliptic equations, which require spatial boundary conditions~\cite{DeFelice:2018ewo,DeFelice:2021hps}. In black-hole backgrounds of the minimal theory of bigravity, regularity at spatial infinity removes the growing solution of the shadowy mode, while the coefficient of the decaying one is left free and is expected to depend on the environment~\cite{Minamitsuji:2023lvi,Minamitsuji:2024kuo}. In our case, we require that the instantaneous field carries no such independent algebraic tail to infinity. In terms of the elliptic equation~\eqref{eq:EQ} for $Q^\I$, this means that $Q^\I$ at a radius $\rho$ is determined by its source, built from $W^\I$ and $\partial_tW^\I$, at larger radii only: a source localized near the black hole produces no field $Q^\I$ outside of it. This differs from the usual Coulomb-like choice, in which such a source produces a multipole field $\propto\rho^{-\ell}$ outside of it. Indeed, that choice would require a condition at the horizon, which regularity does not provide, since both $\rho^{\ell+1}$ and $\rho^{-\ell}$ are regular there. With our prescription of excluding the independent algebraic tail, the problem at $\mu=0$ and nonzero frequency reduces to that of GR (Appendix~\ref{app:GR-massless-domain}), so that the Schwarzschild QNMs are recovered.\footnote{We have also considered boundary conditions of the form
		\begin{equation*}
			Z \sim Z_\text{out} + \kappa(\Omega) Z_\text{tail} \,,
		\end{equation*}
		where $Z_\text{out}$ is the outgoing solution and $Z_\text{tail}$ is the $r^{-\ell}$ tail. Then, we investigated the QNM spectrum for several choices of $\kappa$: first, we chose a constant scaling as $(r_s\mu)^2$, as suggested by the way the mass enters the linear equations and by the $\mu^2$ scaling of the mass-induced cubic interaction which sources second-order tensor perturbations in cosmology~\cite{Fujita:2019tov}. We then investigated functions of $\Omega$ decaying at large frequency such as the response of a damped harmonic oscillator. In all cases considered, additional growing modes appear, and some of them keep a growth rate of order 1 when the amplitude of $\kappa$ goes to zero. Even if their excitation factors vanish in this limit, these modes dominate at sufficiently late times for any $\mu\neq0$ as soon as they are excited, so that the continuity of the massless limit is not uniform in time. }
	
	For the homogeneous problem that defines the modes, excluding the $\rho^{-\ell}$ solution is sufficient. For the initial-value problem, the same condition also fixes the initial value of $Q^\I$, which is not free: it is computed from those of $W^\I$ and $\partial_tW^\I$ with the corresponding Green's function of $\partial_\rho^2-L/\rho^2$, given in Appendix~\ref{app:spectral-domain}.
	
	Together, horizon regularity, the decaying radiative branch in the initial Laplace domain and the additional instantaneous-sector closure impose one linear condition at the horizon and three at infinity. These four conditions fix the coefficients $\mathcal{C}$ through a linear system
	\begin{equation}
		M(\Omega)\,\mathcal{C} = b(\Omega) \,,
	\end{equation}
	where $M$ depends on the equations and the fixed endpoint domain, while $b$ depends on the compatible initial data. Away from branch points and exceptional endpoint normalizations, analytic bases may be chosen locally on the selected frequency sheet. If $D(\Omega) = \det M(\Omega)\ne0$, the solution is unique. A simple zero of a regularized matching determinant gives a pole of the corresponding resolvent; its residue in a particular field response is weighted by the initial-data projection and may vanish for special data. Thus a mode and its excitation by a specified source are distinct statements.
	
	Our numerical method consists in computing the zeros of this determinant by integrating the three horizon solutions outwards and the outgoing solution inwards and building at a matching point $\rho_\text{match}$ the $4\times4$ matrix whose columns are $(W^\I,\partial_\rho W^\I, Q^\I, \partial_\rho Q^\I)$ for these four solutions. For independent, regularly normalized endpoint columns, a zero $D(\Omega_m)=0$ means that the homogeneous horizon and infinity subspaces intersect. The sheet must then be specified to interpret this zero as a physical growing mode or as a continued resonance. Abel's identity multiplies $D$ by a nonzero factor when the matching point is changed, so its zeros are matching-point independent. A small determinant by itself does not fix the excitation amplitude.
	
	Concretely, we work in the compactified coordinate $u = 1 - 1/\rho$. Since the equations are singular at $u = 0$ (horizon) and $u = 1$ (infinity), we expand their solution in asymptotic series, which we use to start the integration at a distance $\varepsilon$ from each end. Finally, the reality symmetry maps $(\Omega,k)$ to $(-\Omega^*,-k^*)$ and the radial fields to their complex conjugates. With the corresponding endpoint continuation we therefore restrict to $\re\Omega\geq0$.
	
	\subsubsection{Choice of sheet}
	\label{sec:sheets}
	
\begin{figure}[!htb]
		\centering
		\includegraphics{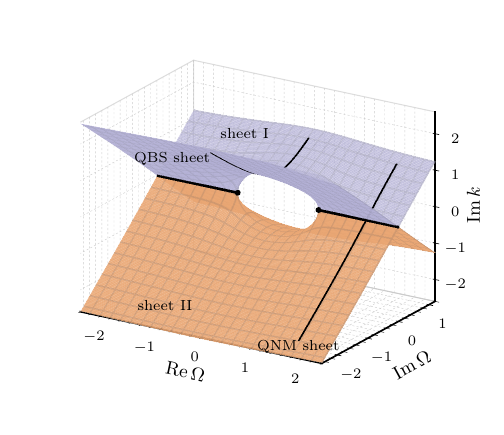}
		\caption{The two sheets shown over the $\Omega$-plane at $r_s\mu = 0.8$. Sheet~I ($\im k>0$, decay at spatial infinity) and sheet~II ($\im k<0$) are glued, and cross each other, along the real half-lines $|\Omega|\geq r_s\mu$ (thick lines). The black bands show the continuation from the upper half-plane that defines the QNM sheet (onto sheet~II) and the QBS sheet (staying on sheet~I).}
		\label{fig:sheets}
	\end{figure}

	The outgoing solution was selected by its spatial decay where the Laplace transform converges. To locate the poles below the inversion line, this solution is continued analytically in $\Omega$, together with $k$. Since $\im k$ vanishes only for real $\Omega$ with $\abs{\Omega}\geq r_s\mu$, we label the two sheets by its sign. On sheet~I, $\im k>0$ and the outgoing solution decays at spatial infinity; on sheet~II, $\im k<0$ and it grows, as a Schwarzschild QNM does. An explicit choice is $k_{\rm I}=\ii\sqrt{(r_s\mu)^2-\Omega^2}$, with the principal square root, and $k_{\rm II}=-k_{\rm I}$. The two sheets are glued along the real half-lines $|\Omega|\geq r_s\mu$; the segment $(-r_s\mu,r_s\mu)$ is not a cut, since $k$ is continuous across it. They are shown in Fig.~\ref{fig:sheets}. Starting from the upper half of sheet~I, where the inversion line lies, two continuations can be used in the lower half-plane: the \emph{QNM sheet} combines the upper half of sheet~I with the lower half of sheet~II, while the \emph{QBS sheet} is sheet~I everywhere. Their singularities are the following.
	\begin{itemize}
		\item On the QBS sheet, the branch points $\Omega=\pm r_s\mu$ and the cuts along the real half-lines $\abs{\Omega}\geq r_s\mu$. There is no other cut, since the outgoing solution decays exponentially at infinity and depends analytically on $\Omega$ (Appendix~\ref{app:spectral-analyticity}); we also checked this numerically on the imaginary axis and on the segment $(-r_s\mu,r_s\mu)$. The poles are the QBS (Sec.~\ref{sec:bound}) and the damped modes (Sec.~\ref{sec:damped}).
		\item On the QNM sheet, the cut along the segment $(-r_s\mu,r_s\mu)$ and, as in GR, a cut along the negative imaginary axis\footnote{In GR, long-range backscattering makes the analytically continued outgoing solution nonanalytic at $\Omega=0$~\cite{Leaver:1986gd,Berti:2009kk}. Using the PG time does not change this, since it only multiplies the Green's function by a factor $e^{\ii\Omega[F(\rho)-F(\rho')]}$, analytic in $\Omega$ (Appendix~\ref{app:GR-Green}). In MTMG with $\mu>0$, $\Omega=0$ is not a branch point of $k$, whose branch points are the two mass thresholds. Additional cuts concern the analytic continuation of the full outgoing solution. We checked numerically that the outgoing solutions continued from either side of the negative imaginary axis are not proportional, so that this cut is indeed present in MTMG.}. The poles in the lower half-plane are the QNMs connected to those of Schwarzschild (Sec.~\ref{sec:qnm}).
	\end{itemize}

\begin{figure}[!htb]
		\centering
		\begin{subfigure}[t]{0.48\linewidth}\centering
			\includegraphics{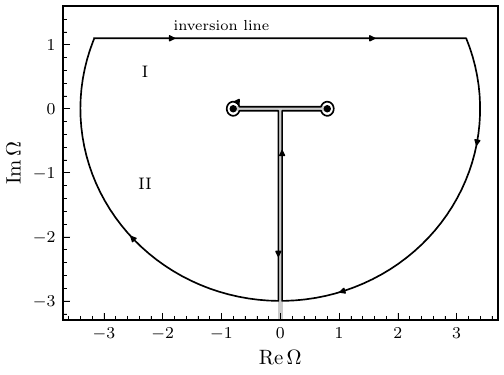}
			\caption{cuts of the QNM sheet}\label{fig:contours:a}
		\end{subfigure}\hfill
		\begin{subfigure}[t]{0.48\linewidth}\centering
			\includegraphics{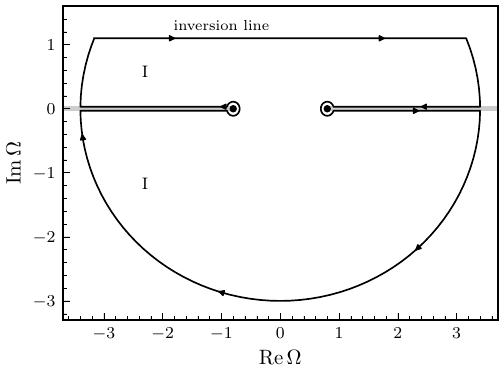}
			\caption{cuts of the QBS sheet}\label{fig:contours:b}
		\end{subfigure}
		\caption{Schematic contour deformations of the same initial inversion line, for two choices of radiative chart at $r_s\mu = 0.8$. Black dots are the mass thresholds. In~\subref{fig:contours:a}, the lower half-plane is on sheet~II and the vertical gray band is the cut along the negative imaginary axis. In~\subref{fig:contours:b}, the lower half-plane is on sheet~I. The large arc and the small detours around the branch points are implicit in the sketch. Roman numerals identify the wavenumber sheets.}
		\label{fig:contours}
	\end{figure}

	The inversion line lies in the upper half of sheet~I, above all singularities. A pole on sheet~I with $\im\Omega>0$ is therefore a growing mode: it contributes a term growing as $e^{\im\Omega\,\tau}$ whenever the initial data excite it. The other contributions depend on how the contour is closed in the lower half-plane, as shown in Fig.~\ref{fig:contours}. With the cuts of the QNM sheet, the lower half-plane is taken on sheet~II and the contour runs along both sides of the segment $(-r_s\mu,r_s\mu)$ and of the negative imaginary axis (Fig.~\ref{fig:contours:a}). With the cuts of the QBS sheet, the lower half-plane is taken on sheet~I and the contour runs along both sides of the half-lines $\abs{\Omega}\geq r_s\mu$ (Fig.~\ref{fig:contours:b}). In both cases, the perturbation is the sum of the enclosed pole contributions, of the integrals along the cuts and of the contribution of the large arc.
	
	Both contours give the same answer, since they are deformations of the same inversion line. For a finite truncation of the inversion line, this equality holds provided that all contributions, including those from the large arc and the small detours around the branch points, are retained. The individual pole, cut and arc contributions may differ. This identity does not require the mode sum to converge. The growing poles of sheet~I appear in both representations. The upper half of sheet~II, on the other hand, is never enclosed: a zero of $D$ there is not a growing mode. It can still affect the response through the cut integrals, as unphysical-sheet poles (resonances and virtual states) do in scattering theory~\cite{Taylor:1972pty}.
	%	Both contours give the same answer, since they are deformations of the same inversion line: only the split of the response between residues and cut integrals differs. This holds exactly for an arc of finite radius, with small disks removed around the branch points, and does not require the sum over the modes to converge. The growing poles of sheet~I appear in both representations. The upper half of sheet~II, on the other hand, is never enclosed: a zero of $D$ there is not a growing mode. It can still affect the response through the cut integrals, as unphysical-sheet poles (resonances and virtual states) do in scattering theory~\cite{Taylor:1972pty}.
	
	\section{Results}
	\label{sec:results}
	
\begin{figure}[!htb]
		\centering
		\includegraphics{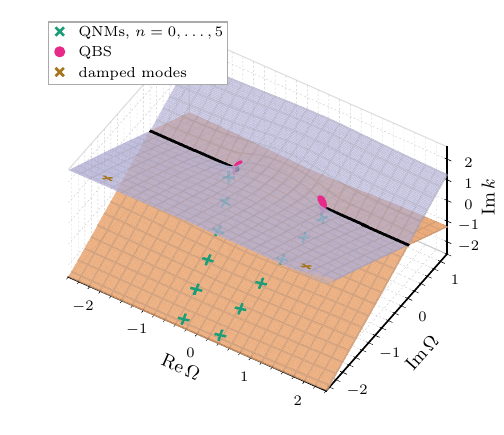}
		\caption{Zeros of $D$ for $\ell = 2$ at $r_s\mu = 0.8$, with their images $-\Omega^*$, drawn on the sheets they belong to: the QNMs $n = 0,\dots,5$, the six lowest QBS and the pair of damped modes.}
		\label{fig:spectrum}
	\end{figure}

	In this section, we summarize our numerical findings for the different modes. We find three families of zeros of $D$, shown in Fig.~\ref{fig:spectrum} on the sheets of Fig.~\ref{fig:sheets}: the QNMs connected to those of Schwarzschild, on sheet~II (Sec.~\ref{sec:qnm}); a hydrogen-like ladder of QBS just below the threshold $\re\Omega = r_s\mu$, on sheet~I (Sec.~\ref{sec:bound}); and strongly damped modes of sheet~I (Sec.~\ref{sec:damped}). We use a root-finding method on $D$ at some matching point $u_\text{match}$ to find the modes and confirm each root by varying the matching point, the tolerances and the start of the asymptotic series.
	
	\subsection{Quasinormal modes}
	\label{sec:qnm}
	
\begin{figure}[!htb]
		\centering
		\begin{subfigure}[t]{0.49\linewidth}\centering
			\includegraphics{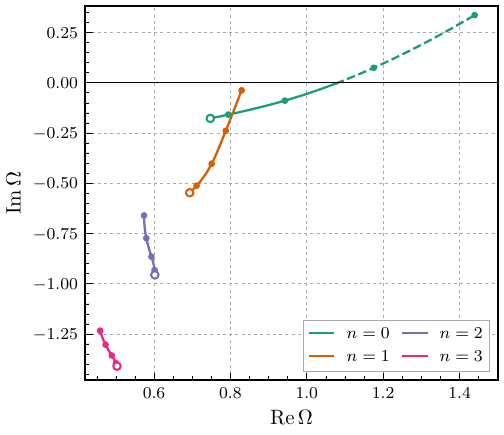}
			\caption{$\ell = 2$, $0\leq r_s\mu\leq2$}\label{fig:qnm:a}
		\end{subfigure}\hfill
		\begin{subfigure}[t]{0.49\linewidth}\centering
			\includegraphics{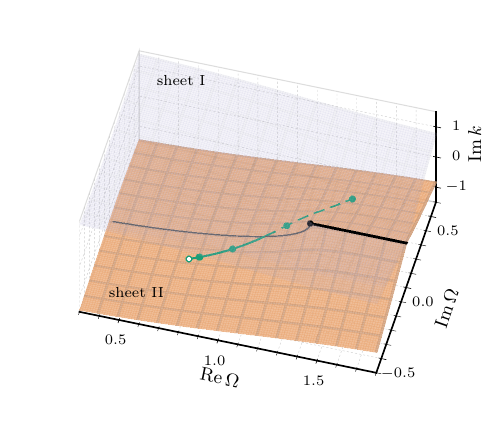}
			\caption{$\ell = 2$, $n = 0$ on the sheets of Fig.~\ref{fig:sheets}}\label{fig:qnm:b}
		\end{subfigure}
		\caption{Schwarzschild-connected QNMs. \subref{fig:qnm:a} Trajectories of the overtones $n = 0,\dots,3$ in the complex plane as the mass increases. The open circles are the Schwarzschild values ($r_s\mu = 0$) and the dots mark $r_s\mu = 0.5, 1, 1.5, 2$. Dashed lines indicate continuation over the real axis outside of the physical sheet.~\subref{fig:qnm:b} Evolution of the fundamental mode for $\ell=2$, from the QNM sheet to the $\im\Omega>0$ half-plane of sheet~II. The sheets are drawn at the crossing mass $r_s\mu_c = 1.3129$ and the trajectory is represented for $0\leq r_s\mu\leq2$ at the height $\im k$ it has at $r_s\mu_c$. Only the region around the trajectory is shown. The surface is seen from above, from the side $\im\Omega<0$, and sheet~I is drawn faint so that sheet~II shows through it. The open circle is the Schwarzschild value and the dots mark $r_s\mu = 0.5, 1, 1.5, 2$. The gray line is the segment $(-r_s\mu_c, r_s\mu_c)$ of the real axis on sheet~II, which the mode crosses before continuing (dashed) in the upper half of sheet~II.}
		\label{fig:qnm}
	\end{figure}

	On the QNM sheet, we find a discrete set of modes which are presented in Fig.~\ref{fig:qnm}. At $\mu = 0$ these modes are the Schwarzschild axial QNMs, which we recover to all digits shown~\cite{Leaver:1985ax,Berti:2009kk}:
	\begin{equation}
		\Omega_{\ell=2} = 0.747343368836 - 0.177924631378\,\ii\,,\qquad
		\Omega_{\ell=3} = 1.198886576875 - 0.185406095890\,\ii\,.
	\end{equation}
	We further confirm our method by recovering the $\ell=2$ overtones up to $n=9$. For a simple Schwarzschild-connected root, away from thresholds and exceptional endpoint normalizations, analyticity in $\mu^2$ permits a local expansion. The computed trajectories are consistent with
	\begin{equation}\label{eq:c2}
		\Omega_n = \Omega_n^\mathrm{GR} + c_n\,(r_s\mu)^2 + \mathcal{O}\!\left[(r_s\mu)^4\right].
	\end{equation}
	For the fundamental mode of $\ell = 2$ we find $c_0 = 0.1857 + 0.0729\,\ii$, which confirms independently the result of~\cite{Roussille:2024xwr}. The coefficients of the fundamental mode and the first three overtones of $\ell = 2,3,4$ are given in App.~\ref{app:QNM}. For the tabulated modes $\im c_n>0$: the leading small-mass correction reduces their damping. The real part increases for the least-damped modes and barely changes for the higher overtones. For the fundamental mode, the shift decreases with $\ell$. As the mass grows, the modes move towards the real axis (see Fig.~\ref{fig:qnm}), as the QNMs of massive fields do~\cite{Ohashi:2004wr,Konoplya:2004wg}. The fundamental mode reaches it at $r_s\mu_c = 1.3129$ for $\ell = 2$.
	
	However, reaching the real axis does not make these modes unstable. Indeed, all along their trajectories, the QNMs are zeros on sheet~II. When a mode reaches the real axis, it lies \emph{below} the threshold, $\Omega_c<r_s\mu_c$, i.e.\ between the branch points, where the two sheets are not glued; there $k$ is purely imaginary with $\im k<0$. Continued beyond $\mu_c$, the mode therefore moves into the upper half of sheet~II, with $\im\Omega>0$ but $\im k<0$. As explained in Sec.~\ref{sec:method}, the resulting solution is spatially unbounded and is not a growing eigenmode of the adopted retarded problem. Thus this subthreshold crossing does not signal an instability, in contrast with the growing QBS on sheet~I. Away from the branch points, a real-axis crossing that connects this continued sheet-II root to the physical upper half of sheet~I must occur on $|\re\Omega|>r_s\mu$. Crossings through the threshold points themselves require separate analysis. We found no physical-sheet crossing of the Schwarzschild-connected family in the range studied.
	
	\subsection{Quasi-bound states}
	\label{sec:bound}
	
\begin{figure}[!htb]
		\centering
		\begin{subfigure}[t]{0.48\linewidth}\centering
			\includegraphics{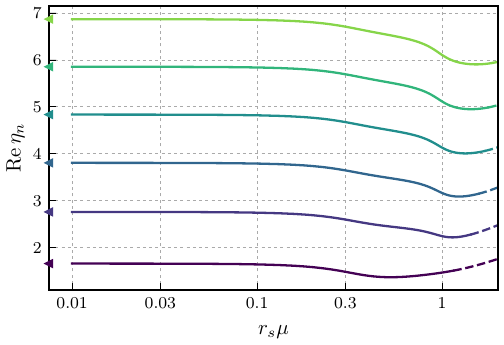}
			\caption{real part}\label{fig:eta:a}
		\end{subfigure}\hfill
		\begin{subfigure}[t]{0.48\linewidth}\centering
			\includegraphics{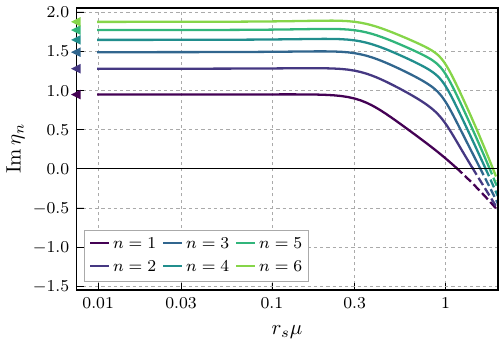}
			\caption{imaginary part}\label{fig:eta:b}
		\end{subfigure}
		\caption{Parameter $\eta_n = (r_s\mu)\big/\sqrt{8\,(1 - \Omega_n/r_s\mu)}$ for the six lowest QBS of $\ell = 2$. Solid: growing ($\im\Omega>0$); dashed: decaying. The triangles at the left edge are the limits $\eta_n^{(0)}$ of the scaled connection problem described in Appendix~\ref{app:small-mass-domain}.}
		\label{fig:eta}
	\end{figure}

	On the QBS sheet, below the threshold $\re\Omega<r_s\mu$, we find a sequence of zeros consistent with an infinite ladder accumulating at $\Omega = r_s\mu$; in Fig.~\ref{fig:spectrum} they form the cluster next to the branch points. Those with $\im\Omega>0$ lie on the physical sheet and are genuine instabilities of the exterior problem with the specified instantaneous-sector closure. We label them $n = 1,2,\dots$ by increasing $\re\Omega$ and follow the lowest ones for $\ell = 2,\dots,6$ from $r_s\mu = 0.01$ to $r_s\mu = 2$--$4$. Fig.~\ref{fig:eta} shows them for $\ell = 2$ and some numerical values are given in App.~\ref{app:QBS}.
	
\begin{figure}[!htb]
		\centering
		\begin{subfigure}[t]{0.48\linewidth}\centering
			\includegraphics{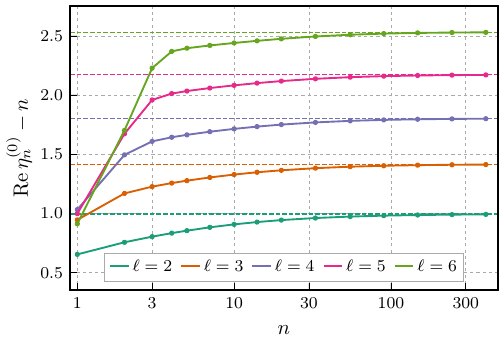}
			\caption{real part}\label{fig:defect:a}
		\end{subfigure}\hfill
		\begin{subfigure}[t]{0.48\linewidth}\centering
			\includegraphics{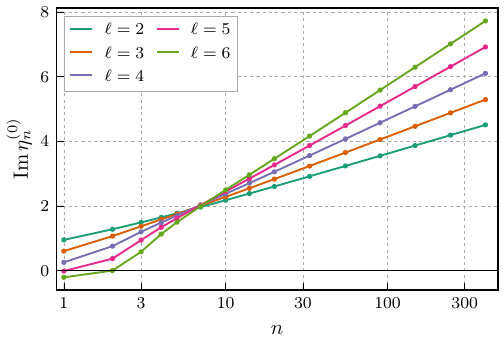}
			\caption{imaginary part}\label{fig:defect:b}
		\end{subfigure}
		\caption{Small-mass limit $\eta_n^{(0)}$ of the parameter $\eta_n$ of Eq.~\eqref{eq:eta} for $\ell = 2,\dots,6$ (logarithmic scale in $n$). The dashed lines in~\subref{fig:defect:a} are extrapolated estimates of the limits $\nu_\infty$ of $\re\eta_n^{(0)} - n$ as $n\to\infty$.}
		\label{fig:defect}
	\end{figure}

	We can write this sequence of modes as
	\begin{equation}\label{eq:eta}
		\Omega_n = r_s\mu\left[1 - \frac{(r_s\mu)^2}{8\eta_n^2}\right] \,,
	\end{equation}
	introducing $\eta_n$ as an exact complex reparametrization, with the square-root branch chosen continuously and with positive real part for the levels shown. For each fixed $n$, Fig.~\ref{fig:eta} indicates a finite limit $\eta_n^{(0)}$ as $\mu\to0^+$, and the computed small-mass sequences are consistent with
	\begin{equation}
		\eta_n = \eta_n^{(0)} + \mathcal{O}\!\left[(r_s\mu)^2\right] .
	\end{equation}
	This limit is singular. By Eqs.~\eqref{eq:k} and~\eqref{eq:eta}, the decay length of the QBS at infinity, $r_s/\im k$, grows as $r_s/(r_s\mu)^2$ when $\mu\to0$ (see also Sec.~\ref{sec:constraints}). Directly setting $\mu=0$ at fixed $\rho$ loses the QBS binding problem. The relevant limit is taken at fixed $(r_s\mu)^2\rho$: it is a hydrogen-like problem far from the black hole, in which the horizon shrinks to the origin. Its inner boundary condition is obtained by matching with the static solutions regular at the horizon, in the intermediate region $1\ll\rho\ll(r_s\mu)^{-2}$. The static GR branch with $Q^\I\sim\rho^{-\ell}$ is not regular at the horizon, and matching excludes its independent counterpart in the leading inner expansion of the scaled far solution. The eigenvalues of this limiting problem give $\eta_n^{(0)}$, shown as triangles in Fig.~\ref{fig:eta}. The details are given in Appendix~\ref{app:small-mass-domain}.
	The real part of $\eta_n^{(0)}$ is $\re\eta_n^{(0)} = n + \nu_n$, with a quantum defect $\nu_n$ of order one. Therefore, the QBS can be written as a hydrogen-like spectrum:
	\begin{equation}\label{eq:ladder}
		\Omega_n = r_s\mu\left[1 - \frac{(r_s\mu)^2}{8\big(\eta_n^{(0)}\big)^2}\right] + \mathcal{O}\!\left[(r_s\mu)^5\right] \,.
	\end{equation}
	The defect $\nu_n$ is not an integer and depends on $n$ and $\ell$, as shown in Fig.~\ref{fig:defect:a}. The numerical large-$n$ sequence is consistent with a limiting value $\nu_\infty$. The imaginary part of $\eta_n^{(0)}$ depends on $\ell$ and shows an approximately logarithmic large-$n$ trend over the computed range, as shown in Fig.~\ref{fig:defect:b}. For a massive scalar~\cite{Detweiler:1980uk,Dolan:2007mj} or Proca~\cite{Rosa:2011my} field on Schwarzschild, the QBS are also hydrogen-like, but the principal quantum number is an integer at leading order: $\eta_n\to N = j + 1 + n'$, with $j$ the total angular momentum and $n'\geq0$ (at leading order in $r_s\mu$, our $\eta$ coincides with the parameter $\nu$ of~\cite{Rosa:2011my}).
	
	Given the form of Eq.~\eqref{eq:ladder}, the imaginary part of the frequency scales at low mass as $(r_s\mu)^3$:
	\begin{equation}\label{eq:Cn}
		\im\Omega_n \simeq C_n\,(r_s\mu)^3\,,\qquad
		C_n = -\frac{\im\left[\big(\eta_n^{(0)}\big)^{-2}\right]}{8} \,.
	\end{equation}
	For $\ell = 2$, $n = 1$, $C_1 = 0.0297>0$: a single admissible growing mode establishes linear mode instability of the chosen exterior problem. Among the $\ell=2$ branches and masses studied, the largest growth found is $\im\Omega = 0.0130$ ($n = 1$, $r_s\mu\approx0.85$).
	
	\subsection{Damped modes}
	\label{sec:damped}
	
	\begin{figure}[!htb]
		\centering
		\includegraphics{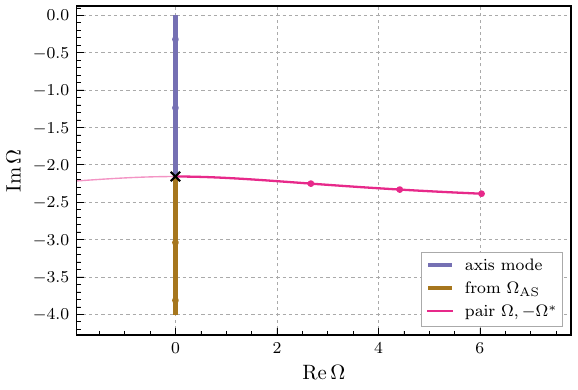}
		\caption{Strongly damped modes of the QBS sheet for $\ell = 2$. A purely imaginary mode (\enquote{axis mode}) and a second imaginary root approaching the algebraically special frequency $\Omega_\mathrm{AS} = -4\ii$ as $\mu\to0^+$ collide at $r_s\mu_* = 0.5680$ and $\Omega_* = -2.1580\,\ii$, and become a pair $\Omega$, $-\Omega^*$. The mirror member $-\Omega^*$ is drawn faint. The dots mark $r_s\mu = 0.25, 0.5$ on the imaginary axis and $r_s\mu = 1, 1.5, 2$ on the pair. The picture stays similar at other values of $\ell$.}
		\label{fig:damped}
	\end{figure}
	
	Away from the real axis, the QBS sheet also contains purely damped modes, shown in Fig.~\ref{fig:damped}. Some numerical values are given in App.~\ref{app:QBS}. For small masses a purely imaginary mode $\Omega = -\ii\gamma_>$ appears, with the numerical scaling $\gamma_> \propto (r_s\mu)^{3/2}$. A second imaginary root approaches, as $\mu\to0^+$, the algebraically special frequency of Schwarzschild~\cite{Chandrasekhar:1984mgh,MaassenvandenBrink:2000iwh}, $\Omega_\mathrm{AS} = -\ii(\ell-1)\ell(\ell+1)(\ell+2)/6$. It behaves like $\Omega = \Omega_\mathrm{AS} + \ii\gamma_<$ with $\gamma_< \propto (r_s\mu)^{2}$. The two roots collide at some critical value of mass $\mu_*$ (for $\ell = 2$, $r_s\mu_* = 0.567996$ and the value of $\Omega$ is $\Omega_* = -2.157998\,\ii$). They then form a pair $\Omega$, $-\Omega^*$ moving away from the axis. These modes stay on sheet~I even when $\abs{\re\Omega}>r_s\mu$: a zero can only change sheet by crossing the real half-lines $\abs{\Omega}\geq r_s\mu$, which these modes never approach. Lying in the lower half of sheet~I, they can appear explicitly as residues in the QBS contour representation. In a valid deformation to the QNM representation, the same total response is redistributed among its non-pole contributions; this is not an equality between individual residues and a single cut term.
	
	Although its frequency tends to $\Omega_\mathrm{AS}$, the second mode does not tend to a QNM of GR. Indeed, for $\Omega=-\ii\gamma$ on sheet~I, $k=\ii\sqrt{\gamma^2+(r_s\mu)^2}$ tends to $-\Omega$ as $\mu\to0$, whereas the Schwarzschild QNMs satisfy $k=\Omega$: in the limit, the mode is not on the sheet of the GR QNMs. Furthermore, the boundary conditions at the algebraically special frequency are subtle even in GR~\cite{MaassenvandenBrink:2000iwh}.
	
	\subsection{Growth times and possible constraints on the tensor mass}
	\label{sec:constraints}
	
	The growing QBS provides a possible test of the tensor mass, provided that the exterior problem of Sec.~\ref{sec:method} describes the black hole and the spatial region occupied by the mode. To restore units unambiguously, we denote the physical tensor rest mass by $m_T$ and write
	\begin{equation}
		\mu=\frac{m_Tc}{\hbar},\qquad
		t_M=\frac{GM}{c^3},\qquad
		r_s\mu=\frac{2t_Mm_Tc^2}{\hbar}.
		\label{eq:constraint-units}
	\end{equation}
	Here $M$ is the physical black-hole mass, whereas $\mu$ is an inverse length. The rest mass $m_T$ should not be identified with the bare parameter $m_g$ in Eq.~\eqref{eq:action}. The frequency in inverse seconds is $\omega=\Omega/(2t_M)$, and the amplitude of a growing mode is proportional to $\exp(\omega_I t)$, with $\omega_I=\im\omega$. Its amplitude e-folding time is therefore
	\begin{equation}
		\tau_{\rm amp}=\frac{2t_M}{\im\Omega_1}
		\simeq\frac{1}{4C_1t_M^2}
		\left(\frac{\hbar}{m_Tc^2}\right)^3,
		\qquad r_s\mu\ll1.
		\label{eq:tau}
	\end{equation}
	The last expression uses $C_1\simeq0.0297$ from Eq.~\eqref{eq:Cn}. Outside the small-mass regime the computed function $\im\Omega_1(r_s\mu)$ must be used instead. A quadratic perturbation energy, when applicable, has half this e-folding time.
	
	To translate a growth rate into a survival criterion, let $A_{\rm seed}$ be the initial amplitude projected onto the growing mode and $A_{\rm tol}>A_{\rm seed}$ the largest amplitude compatible with the assumed approximately stationary configuration. Defining $\mathcal N\equiv\ln(A_{\rm tol}/A_{\rm seed})$, linear growth remains below this tolerance for a time $T$ if $\omega_I T\lesssim\mathcal N$, or $\tau_{\rm amp}\gtrsim T/\mathcal N$. For a fixed mass this gives
	\begin{align}
		m_Tc^2&\lesssim E_T\equiv
		\hbar\left(\frac{\mathcal N}{4C_1t_M^2T}\right)^{1/3}
		\nonumber\\
		&\simeq\SI{1.46e-23}{\electronvolt}\,
		\mathcal N^{1/3}
		\left(\frac{C_1}{0.0297}\right)^{-1/3}
		\left(\frac{M}{\SI{e9}{\solarmass}}\right)^{-2/3}
		\left(\frac{T}{\SI{e9}{\year}}\right)^{-1/3}.
		\label{eq:bound}
	\end{align}
	This is a conditional linear sensitivity, rather than an inference from the existence of a black hole alone. In particular, $\mathcal N=1$ is a benchmark choice, not a prediction for a physical seed. Linear theory also does not determine whether nonlinear saturation would leave an observable departure from the original black hole.
	
	For comparison with primordial-black-hole estimates, taking $M=\SI{5e14}{\gram}$, $T=\SI{13.8}{\giga\year}$ and $\mathcal N=1$ in Eq.~\eqref{eq:bound} gives $E_T\simeq\SI{1.53e-5}{\electronvolt}$. This gives the fixed-mass estimate associated with the approximate evaporation mass scale~\cite{Carr:2020gox}; it is not a bound established by an observed population of such objects. Near the end of evaporation, or for a black hole that has grown substantially by accretion, the fixed-mass approximation must be replaced. If the same mode can be followed adiabatically and $m_T$ is constant, the relevant accumulated growth is
	\begin{equation}
		\ln\frac{A(T)}{A(0)}\simeq
		4C_1\left(\frac{m_Tc^2}{\hbar}\right)^3
		\int_0^T t_M(t)^2\,\dd t,
		\label{eq:mass-history-growth}
	\end{equation}
	within the same small-mass regime. Thus an independently justified mass history, rather than the current mass multiplied by an assumed age, is required for an observational application.
	
	At small mass, the growing mode is not localized near the black hole. Using Eqs.~\eqref{eq:ladder} and~\eqref{eq:k}, its decay length at infinity is
	\begin{equation}
		R_{{\rm dec},n}\equiv\frac{r_s}{\im k_n}
		\simeq\mathcal F_n\frac{r_s}{(r_s\mu)^2},\qquad
		\mathcal F_n\equiv\frac{2|\eta_n^{(0)}|^2}{\re\eta_n^{(0)}},
		\label{eq:cloud-radius}
	\end{equation}
	with $\mathcal F_1=4.39$ for $\ell=2$. Its values at $m_Tc^2=E_T$ are given in Table~\ref{tab:astrophysical-sensitivity}.
	
	For the benchmarks below, the mode can extend far beyond the region where the vacuum Schwarzschild solution is a good approximation. For $M=\SI{10}{\solarmass}$, $R_{{\rm dec},1}\simeq\SI{19}{\parsec}$, much larger than the typical distance between stars. For a galactic black hole, the relevant scale is the sphere of influence $R_{\rm inf}=GM/\sigma^2$, where $\sigma$ is the stellar velocity dispersion~\cite{Zhang2024}: for $M=\SI{e9}{\solarmass}$ and $\sigma=\SI{200}{\kilo\metre\per\second}$, $R_{\rm inf}\simeq\SI{110}{\parsec}$, whereas $R_{{\rm dec},1}\simeq\SI{9}{\kilo\parsec}$. More generally, $R_{{\rm dec},1}>R_{\rm inf}$ whenever $r_s\mu<\sqrt{2\mathcal F_1}\,\sigma/c\simeq2\times10^{-3} (\sigma/\SI{200}{\kilo\metre\per\second})$, which is satisfied by the galactic benchmarks in Table~\ref{tab:astrophysical-sensitivity} at this representative value of $\sigma$. The surrounding matter and the galactic potential then modify the mode, and the estimate~\eqref{eq:bound} cannot be turned into a bound for these black holes without a model of their environment.
	
	\begin{table}[!htb]
		\caption{Mass scales $E_T$ of Eq.~\eqref{eq:bound}, with $C_1=0.0297$, $T=\SI{e9}{\year}$ and $\mathcal N=1$, and corresponding values of $r_s\mu$ and of the decay length $R_{{\rm dec},1}$ of Eq.~\eqref{eq:cloud-radius}, with $\mathcal F_1=4.39$. Those values assume that the bound~\eqref{eq:bound} is saturated: $E_T=m_Tc^2$. These are illustrative mass scales, not bounds for particular observed objects.}
		\label{tab:astrophysical-sensitivity}
		\begin{ruledtabular}
			\begin{tabular}{cccc}
				$M$ [\si{\solarmass}] & $E_T$ [\si{\electronvolt}] & $r_s\mu$
				& $R_{{\rm dec},1}$ [\si{\parsec}]\\
				\hline
				\num{10}    & \num{3.15e-18} & \num{4.72e-7} & \num{18.9}\\
				\num{e6}    & \num{1.46e-21} & \num{2.19e-5} & \num{8.76e2}\\
				\num{4.3e6} & \num{5.53e-22} & \num{3.56e-5} & \num{1.42e3}\\
				\num{e9}    & \num{1.46e-23} & \num{2.19e-4} & \num{8.76e3}\\
			\end{tabular}
		\end{ruledtabular}
	\end{table}
	
	For comparison, the propagation of gravitational waves gives $m_{T,\mathrm{cos}}c^2\leq\SI{1.92e-23}{\electronvolt}$ at \SI{90}{\percent} credibility~\cite{LIGOScientific:2026fcf}. This bound concerns the tensor mass $m_{T,\mathrm{cos}}$ on the cosmological background, which need not coincide with the tensor mass $m_T$ in the black-hole background, so that it cannot be compared directly with $E_T$.
	
	\section*{Conclusion}
	\label{sec:conclusion}
	
	We have analyzed the axial spectrum of the Schwarzschild solution in the self-accelerating branch of MTMG for multipoles $\ell\geq2$. The reduced system contains one radiative tensor degree of freedom in this parity sector and an instantaneous constraint. Defining its spectrum therefore requires a spatial prescription for the constrained field as well as the usual radiative endpoint conditions. We have made the prescription used in the calculation explicit: the instantaneous field carries no independent algebraic multipole tail, i.e.\ no $\rho^{-\ell}$ term, at infinity. Horizon regularity then supplies three admissible columns, while the pure radiative condition supplies one at infinity, leading to a square matching problem.
	
	The distinction between a continued resonance and a physical growing mode is essential. The Schwarzschild-connected QNMs reduce to the GR frequencies at zero tensor mass and initially receive analytic corrections in $\mu^2$. Some continued roots acquire a positive imaginary part after crossing the real axis below the mass threshold. They remain on the spatially growing sheet and do not become poles in the upper half-plane of the retarded decaying branch. Their positive imaginary part is thus not, by itself, an instability of the chosen initial-value problem. The QBS with $\im\Omega>0$ and $\im k>0$ are different: they satisfy both endpoint prescriptions and are growing eigenmodes. A nonzero excitation coefficient gives their exponentially growing contribution to the response. Changing how a complete inversion contour is drawn cannot remove a pole already present on that physical branch.
	
	The numerical results exhibit a hydrogen-like QBS ladder, together with additional strongly damped branches. For a tracked fixed level admitting the matched small-mass limit, the leading growth or damping rate is $\im\Omega_n\simeq C_n(r_s\mu)^3$, with $C_1\simeq0.0297$ for the lowest quadrupolar level. These modes occupy radii of order $r_s(r_s\mu)^{-2}$, so their massless limit must be formulated with a rescaled radius and an inner condition inherited from horizon matching. It is not the fixed-radius GR limit. Conversely, the nonzero-frequency radiative sector at exactly zero mass, with the condition of no independent algebraic tail, satisfies the additional GR constraint. The GR derivation in Appendix~\ref{app:GR} establishes this connection and gives the corresponding master equation and Green's function. The approach of a separate damped branch to the algebraically special frequency does not identify it with an ordinary massless GR QNM.
	
	The QNM and QBS contour descriptions represent the same retarded response when the operator domain and analytic germ are held fixed and all remaining contour contributions are retained. This is a statement about the complete Green's function, rather than an equality between two discrete mode sums. Finite regulated contours suffice to establish the identity; threshold limits, high-frequency arcs and any lateral continuation jump require their own control before an all-time residue expansion or a late-time power law is asserted. In particular, the well-known massive-field tail analyses \cite{Hod:1998ra,Koyama:2001ee,Burko:2004jn} cannot simply be transferred to this coupled constrained system without computing its threshold discontinuity.
	
	The cubic growth law permits a quantitative estimate of the effective tensor mass to which a long-lived approximately Schwarzschild object could be sensitive. This estimate depends on the allowed amplification, the initial perturbation, the history of the black-hole mass and the spatial support of the mode. The last requirement is particularly restrictive for astrophysical black holes: the small-mass QBS cloud can extend beyond the region dominated by the central object. Consequently, the sensitivities in Sec.~\ref{sec:constraints} are conditional and do not by themselves establish a new population-based bound. Applying them to a rotating or environmentally embedded black hole requires the corresponding background and boundary problem.
	
	Within the exterior domain used here, the growing QBS establish a definite linear mode instability. Determining whether the same domain is selected by the complete preferred-slice problem, including the interior and large-distance environment, remains a separate physical question. Changing a homogeneous reconstruction of the multiplier without changing the reduced boundary domain does not shift the frequencies, and no alternative physically derived domain excluding the growing modes has been established here. A global construction, time-domain excitation calculations, the nonlinear endpoint and the extension to rotating backgrounds are the next steps needed to turn this spectral result into a prediction for realistic black holes.
	
	\begin{acknowledgments}
		The work of H.R. is supported by the Alexander von Humboldt Foundation. The work of S.M. is supported in part by JSPS KAKENHI under Grants Nos.~JP24K07017 and JP26K25627 and by the World Premier International Research Center Initiative (WPI), MEXT, Japan. \textbf{Statement on the use of AI.} The authors used Claude Opus 5.5 (Anthropic) to improve their already existing numerical codes (higher precision, better speed, batch treatments), cross-checking with their own results to ensure validity, as well as for proofreading and preparing figures. ChatGPT (OpenAI) was also used to assist analytical derivations, symbolic and numerical cross-checks, the development of verification scripts, and the preparation and revision of the text. The authors retain full responsibility for checking the AI-assisted material and for the accuracy and integrity of the scientific content presented in this article.
	\end{acknowledgments}
	
	\appendix
	\section{Detailed modes data}
	\label{app:tables}
	
	\subsection{Quasinormal modes}
	\label{app:QNM}
	
	Tab.~\ref{tab:qnm} gives the Schwarzschild QNMs and the coefficients $c_n$ of Eq.~\eqref{eq:c2} for the fundamental mode and the first three overtones of $\ell = 2,3,4$.
	
	\begin{table}[!htb]
		\caption{Schwarzschild QNMs $\Omega_n^\mathrm{GR}$ and coefficients $c_n$ of Eq.~\eqref{eq:c2} (least-squares fit of the tracked modes on $r_s\mu\leq0.3$ with terms up to $\mu^6$; about four significant digits).}
		\label{tab:qnm}
		\begin{ruledtabular}
			\begin{tabular}{cccc}
				$\ell$ & $n$ & $\Omega_n^\mathrm{GR}$ & $c_n$ \\
				\hline
				2 & 0 & $0.747343 - 0.177925\,\ii$ & $0.1857 + 0.0729\,\ii$ \\
				& 1 & $0.693422 - 0.547830\,\ii$ & $0.0752 + 0.1368\,\ii$ \\
				& 2 & $0.602107 - 0.956554\,\ii$ & $0.0012 + 0.0988\,\ii$ \\
				& 3 & $0.503010 - 1.410296\,\ii$ & $-0.0091 + 0.0617\,\ii$ \\
				3 & 0 & $1.198887 - 0.185406\,\ii$ & $0.1295 + 0.0334\,\ii$ \\
				& 1 & $1.165288 - 0.562596\,\ii$ & $0.0896 + 0.0828\,\ii$ \\
				& 2 & $1.103370 - 0.958186\,\ii$ & $0.0368 + 0.0951\,\ii$ \\
				& 3 & $1.023924 - 1.380674\,\ii$ & $-0.0018 + 0.0794\,\ii$ \\
				4 & 0 & $1.618357 - 0.188328\,\ii$ & $0.0990 + 0.0192\,\ii$ \\
				& 1 & $1.593263 - 0.568669\,\ii$ & $0.0804 + 0.0517\,\ii$ \\
				& 2 & $1.545419 - 0.959816\,\ii$ & $0.0511 + 0.0693\,\ii$ \\
				& 3 & $1.479673 - 1.367849\,\ii$ & $0.0216 + 0.0705\,\ii$ \\
			\end{tabular}
		\end{ruledtabular}
	\end{table}
	
	\subsection{Quasi-bound states}
	\label{app:QBS}
	
	Tabs.~\ref{tab:qbs05} and~\ref{tab:qbs1} give the QBS of $\ell = 2$ at $r_s\mu = 0.5$ and $r_s\mu = 1$.
	
	\begin{table}[!htb]
		\caption{QBS of $\ell = 2$ at $r_s\mu = 0.5$: the eight lowest levels of the ladder of Sec.~\ref{sec:bound}, with the wavenumber $k$ of Eq.~\eqref{eq:k} on the QBS sheet ($\im k>0$) and the parameter $\eta_n$ of Eq.~\eqref{eq:eta}, and the two imaginary damped modes of Sec.~\ref{sec:damped}, $\Omega = -\ii\gamma_>$ (axis) and $\Omega = \Omega_\mathrm{AS} + \ii\gamma_<$ (AS). All levels of the ladder grow ($\im\Omega>0$).}
		\label{tab:qbs05}
		\begin{ruledtabular}
			\begin{tabular}{cccc}
				$n$ & $\Omega$ & $k$ & $\eta_n$ \\
				\hline
				1 & $0.49556604 + 0.00530402\,\ii$ & $0.03493 + 0.07525\,\ii$ & $1.3619 + 0.6366\,\ii$ \\
				2 & $0.49850815 + 0.00159748\,\ii$ & $0.01858 + 0.04286\,\ii$ & $2.4523 + 1.0652\,\ii$ \\
				3 & $0.49915350 + 0.00074117\,\ii$ & $0.01179 + 0.03139\,\ii$ & $3.4883 + 1.3113\,\ii$ \\
				4 & $0.49944303 + 0.00041167\,\ii$ & $0.00823 + 0.02499\,\ii$ & $4.5112 + 1.4862\,\ii$ \\
				5 & $0.49960390 + 0.00025448\,\ii$ & $0.00611 + 0.02082\,\ii$ & $5.5277 + 1.6227\,\ii$ \\
				6 & $0.49970358 + 0.00016915\,\ii$ & $0.00473 + 0.01785\,\ii$ & $6.5401 + 1.7348\,\ii$ \\
				7 & $0.49976983 + 0.00011854\,\ii$ & $0.00379 + 0.01564\,\ii$ & $7.5500 + 1.8300\,\ii$ \\
				8 & $0.49981614 + 0.00008651\,\ii$ & $0.00311 + 0.01391\,\ii$ & $8.5580 + 1.9128\,\ii$ \\
				\hline
				axis & $-1.23927571\,\ii$ & $1.33634\,\ii$ & --- \\
				AS & $-3.04140234\,\ii$ & $3.08223\,\ii$ & --- \\
			\end{tabular}
		\end{ruledtabular}
	\end{table}
	
	\begin{table}[!htb]
		\caption{Same as Tab.~\ref{tab:qbs05} at $r_s\mu = 1$, for the ten lowest levels. The two imaginary damped modes have collided at $r_s\mu_*$ and form the pair $\Omega$, $-\Omega^*$; only the member with $\re\Omega>0$ is given (the other has $k\to-k^*$).}
		\label{tab:qbs1}
		\begin{ruledtabular}
			\begin{tabular}{cccc}
				$n$ & $\Omega$ & $k$ & $\eta_n$ \\
				\hline
				1 & $0.94280747 + 0.01043569\,\ii$ & $0.02939 + 0.33479\,\ii$ & $1.4604 + 0.1321\,\ii$ \\
				2 & $0.97949903 + 0.01129889\,\ii$ & $0.05305 + 0.20862\,\ii$ & $2.2379 + 0.5759\,\ii$ \\
				3 & $0.98992161 + 0.00588505\,\ii$ & $0.03959 + 0.14716\,\ii$ & $3.1591 + 0.8548\,\ii$ \\
				4 & $0.99395709 + 0.00330609\,\ii$ & $0.02894 + 0.11357\,\ii$ & $4.1272 + 1.0552\,\ii$ \\
				5 & $0.99595041 + 0.00202915\,\ii$ & $0.02184 + 0.09254\,\ii$ & $5.1122 + 1.2092\,\ii$ \\
				6 & $0.99709006 + 0.00133516\,\ii$ & $0.01704 + 0.07813\,\ii$ & $6.1044 + 1.3336\,\ii$ \\
				7 & $0.99780580 + 0.00092673\,\ii$ & $0.01368 + 0.06761\,\ii$ & $7.1002 + 1.4379\,\ii$ \\
				8 & $0.99828575 + 0.00067064\,\ii$ & $0.01123 + 0.05960\,\ii$ & $8.0977 + 1.5276\,\ii$ \\
				9 & $0.99862360 + 0.00050176\,\ii$ & $0.00940 + 0.05329\,\ii$ & $9.0964 + 1.6063\,\ii$ \\
				10 & $0.99887053 + 0.00038574\,\ii$ & $0.00800 + 0.04818\,\ii$ & $10.0956 + 1.6764\,\ii$ \\
				\hline
				pair & $2.66917696 - 2.25301379\,\ii$ & $-2.56139 + 2.34782\,\ii$ & --- \\
			\end{tabular}
		\end{ruledtabular}
	\end{table}
	
	\section{Time evolution and Green's function in GR}
	\label{app:GR}
	
	In this appendix, we repeat the construction of Sec.~\ref{sec:method} for the axial sector of GR, in the same PG coordinates. The GR equations are obtained by setting $\mu=\xi=0$ in the quadratic action~\eqref{eq:L2} \emph{before} varying it, so that the constraint~\eqref{eq:constraint} is absent. The odd-parity gauge freedom of GR then allows one to set $U=0$, so that $W=W^\I$ and $Q=Q^\I$. The use of PG coordinates for GR perturbations is also presented in Appendix~A of Ref.~\cite{Roussille:2024xwr}.
	
	\subsection{Master equation}
	\label{app:GR-action}
	
	Let us define
	\begin{equation}
		f=1-\frac{r_s}{r}\,,\qquad v=\sqrt{\frac{r_s}{r}}\,,\qquad
		K=\dot W^\I-Q^{\I\prime}+\frac{2Q^\I}{r}\,.
		\label{eq:GR-defs}
	\end{equation}
	Setting $\mu=\xi=U=0$ in Eq.~\eqref{eq:L2} and integrating by parts gives, up to a boundary term,
	\begin{equation}
		\frac{\mathcal L_{\rm GR}}{\Mpl^2L}
		=\frac{K^2}{4}+
		\frac{L-2}{4r^2}\left[(Q^\I)^2-2vQ^\I W^\I-f(W^\I)^2\right].
		\label{eq:GR-action}
	\end{equation}
	Variation with respect to $Q^\I$ and $W^\I$ yields
	\begin{equation}
		K'+\frac{2K}{r}=-\frac{L-2}{r^2}\left(Q^\I-vW^\I\right),\qquad
		\dot K=-\frac{L-2}{r^2}\left(fW^\I+vQ^\I\right).
		\label{eq:GR-K}
	\end{equation}
	The first equation is Eq.~\eqref{eq:EQ}. Together these equations also imply that the right-hand side of Eq.~\eqref{eq:lambdaI} vanishes in GR, instead of determining a multiplier. With $\chi=rK/(L-2)$ and $f+v^2=1$, Eqs.~\eqref{eq:GR-K} are solved algebraically:
	\begin{equation}
		W^\I=v\,\partial_r(r\chi)-r\dot\chi\,,\qquad
		Q^\I=-f\,\partial_r(r\chi)-vr\dot\chi\,,
		\label{eq:GR-reconstruction}
	\end{equation}
	and the definition of $K$ then gives the master equation
	\begin{equation}
		-\ddot\chi+2v\dot\chi'+v'\dot\chi+f\chi''+f'\chi'-\mathcal V_\ell\chi=0\,,
		\qquad
		\mathcal V_\ell=\frac{L}{r^2}-\frac{3r_s}{r^3}\,.
		\label{eq:GR-PG-wave}
	\end{equation}
	Conversely, any solution of Eq.~\eqref{eq:GR-PG-wave}, with Eq.~\eqref{eq:GR-reconstruction}, solves the GR equations. The change of time of Sec.~\ref{sec:action2} reads $t=T+F(r)$, with
	\begin{equation}
		F(r)=2\sqrt{r_sr}+r_s\ln\frac{\sqrt{r/r_s}-1}{\sqrt{r/r_s}+1}\,,\qquad
		F'=\frac{v}{f}\,.
		\label{eq:GR-coordinates}
	\end{equation}
	Since $\partial_T=\partial_t$ and $\partial_{r_*}|_T=f\partial_r|_t+v\partial_t$, multiplying Eq.~\eqref{eq:GR-PG-wave} by $f$ gives the Regge--Wheeler equation~\eqref{eq:closed-GR}.
	
	\subsection{Massless limit of the MTMG system}
	\label{app:GR-massless-domain}
	
	The MTMG system at $\mu=0$ differs from GR by the absence of the second equation of~\eqref{eq:GR-K}. To compare them, let $B$ be $r^2$ times the right-hand side of Eq.~\eqref{eq:lambdaI}:
	\begin{equation}
		B=\dot Q^\I-vQ^{\I\prime}+\frac{vQ^\I}{2r}
		-v\dot W^\I-fW^{\I\prime}-\frac{v^2W^\I}{r}\,.
		\label{eq:GR-B}
	\end{equation}
	Equations~\eqref{eq:EQ} and~\eqref{eq:EW} imply
	\begin{equation}
		\left(\partial_r^2-\frac L{r^2}\right)B
		=-\mu^2\left(W^{\I\prime}+\frac{2W^\I}{r}\right),\qquad
		\dot K+\frac{L-2}{r^2}\left(fW^\I+vQ^\I\right)
		=-B'+\frac{2B}{r}-\mu^2W^\I.
		\label{eq:GR-Belliptic}
	\end{equation}
	At $\mu=0$, the first equation gives $B=B_+r^{\ell+1}+B_-r^{-\ell}$. For the outgoing solution of Sec.~\ref{sec:method} at nonzero frequency, which has no $\rho^{-\ell}$ tail, $B$ decays exponentially at infinity where the Laplace transform converges, so that $B=0$; this identity is preserved by analytic continuation. The second equation then reduces to the second equation of~\eqref{eq:GR-K}. Therefore, with the condition at infinity of Sec.~\ref{sec:method}, the massless MTMG problem reduces to the GR one at nonzero frequency, which explains why we recover the Schwarzschild QNMs at $\mu=0$. This argument does not apply to the singular small-mass limit of the QBS discussed in Sec.~\ref{sec:bound}.
	
	\subsection{Initial-value problem and Green's function}
	\label{app:GR-Green}
	
	For initial data $\chi_0(r)=\chi(0,r)$ and $\pi_0(r)=\dot\chi(0,r)$ on the PG slice $t=0$, the Laplace transform $\tilde\chi(\omega,r)$, defined as in Eq.~\eqref{eq:laplace}, obeys
	\begin{equation}
		\mathcal L_{\rm PG}\tilde\chi=\mathcal S_{\rm PG}\,,\qquad
		\mathcal L_{\rm PG}=f\partial_r^2+(f'-2\ii\omega v)\partial_r
		+\omega^2-\ii\omega v'-\mathcal V_\ell\,,\qquad
		\mathcal S_{\rm PG}=-\pi_0+\ii\omega\chi_0+2v\chi_0'+v'\chi_0\,.
		\label{eq:GR-Laplace-source}
	\end{equation}
	This source differs from that of initial data given on a Schwarzschild slice $T=0$. Let $\phi_{\rm H}$ be the solution regular at the future horizon and $\phi_\infty$ the outgoing solution at infinity. They are related to the usual solutions $u_{\rm H}\sim e^{-\ii\omega r_*}$ and $u_\infty\sim e^{\ii\omega r_*}$ of the Regge--Wheeler radial equation by $\phi=e^{\ii\omega F}u$. The Green's function and the response are
	\begin{equation}
		\mathcal G_{\rm PG}(\omega;r,r')
		=\frac{\phi_{\rm H}(r_<)\phi_\infty(r_>)}{f(r')\mathcal W(r')}\,,\qquad
		\tilde\chi(\omega,r)=\int_{r_s}^\infty
		\mathcal G_{\rm PG}(\omega;r,r')\mathcal S_{\rm PG}(\omega,r')\,\dd r'\,,
		\label{eq:GR-Green}
	\end{equation}
	where $\mathcal W=\phi_{\rm H}\phi_\infty'-\phi_{\rm H}'\phi_\infty$ and $r_<$, $r_>$ are the smaller and larger of $r$ and $r'$. The QNMs are the zeros of $D_{\rm GR}=fe^{-2\ii\omega F}\mathcal W$, which is independent of $r$ and equal to the usual Wronskian of $u_{\rm H}$ and $u_\infty$: this is the two-dimensional counterpart of the determinant $D$ of Sec.~\ref{sec:method}. If $\mathcal G_{\rm RW}$ is the Green's function of the Regge--Wheeler operator, normalized with $\delta(r_*-r_*')$,
	\begin{equation}
		\mathcal G_{\rm PG}(\omega;r,r')
		=e^{\ii\omega[F(r)-F(r')]}\,\mathcal G_{\rm RW}(\omega;r_*,r_*')\,.
		\label{eq:GR-kernel-map}
	\end{equation}
	At fixed $r$ and $r'$, the factor $e^{\ii\omega[F(r)-F(r')]}$ is analytic and nonzero in $\omega$. It changes neither the pole locations nor the position of the branch cut along the negative imaginary axis, which comes from the long-range part of the Regge--Wheeler potential~\cite{Leaver:1986gd,Ching:1994bd}; it modifies the residues and the discontinuity across the cut. As in Sec.~\ref{sec:method}, the time-domain response is then the sum of the QNM pole contributions, of the integral along the cut and of the high-frequency contribution~\cite{Leaver:1986gd,Nollert:1992ifk,Andersson:1996cm}.

	\section{The exterior spectral domain and the small-mass connection problem}
	\label{app:spectral-domain}
	
	\subsection{Initial-data source and instantaneous inverse}
	
	Set $\tau=t/r_s$, $b=r_s\mu$, $a=L-2$, $f=1-1/\rho$ and $v=\rho^{-1/2}$. In this appendix $w=W^\I$ and $q=Q^\I$ are expressed as functions of $(\tau,\rho)$, and hats denote the Laplace transform in $\tau$. For independent data $w_0(\rho)=w(0,\rho)$ and $p_0(\rho)=\partial_\tau w(0,\rho)$, the vector $Z=(\widehat{w},\widehat{w}',\widehat{q},\widehat{q}')^T$ obeys
	\begin{equation}
		Z'=A Z+F,\qquad
		A=\begin{pmatrix}
			0&1&0&0\\
			A_{21}&A_{22}&-\dfrac{15}{4\rho^{5/2}f}&\dfrac{3}{\rho^{3/2}f}\\
			0&0&0&1\\
			-\dfrac{2\ii\Omega}{\rho}-\dfrac{a}{\rho^{5/2}}&-\ii\Omega&\dfrac{L}{\rho^2}&0
		\end{pmatrix},
		\label{eq:domain-matrix}
	\end{equation}
	where
	\begin{align}
		A_{21}&=\frac{b^2+a/\rho^2+4/\rho^3-\Omega^2
			-\ii\Omega/(2\rho^{3/2})}{f},\qquad
		A_{22}=\frac{2\ii\Omega/\sqrt\rho-4/\rho^2+2/\rho}{f},\nonumber\\
		F&=\begin{pmatrix}
			0\\
			[-p_0+\ii\Omega w_0+2v w_0'-w_0/(2\rho^{3/2})]/f\\
			0\\
			-w_0'-2w_0/\rho
		\end{pmatrix}.
		\label{eq:domain-source}
	\end{align}
	Here primes denote $\partial_\rho$; in the dimensionful formulas below they denote $\partial_r$. These source terms follow from $\widehat{\partial_\tau w}=-w_0-\ii\Omega\widehat{w}$ and $\widehat{\partial_\tau^2w}=-p_0+\ii\Omega w_0-\Omega^2\widehat{w}$; only the homogeneous modal equations permit the unqualified replacement $\partial_\tau\mapsto-\ii\Omega$.
	
	Equation~\eqref{eq:EQ} reads $\mathcal D_\ell q=\mathcal S[w]$, where
	\begin{equation}
		\mathcal D_\ell=\partial_\rho^2-\frac{L}{\rho^2},\qquad
		\mathcal S[w]=\partial_\tau\!\left(\partial_\rho w+\frac{2w}{\rho}\right)
		-\frac{a w}{\rho^{5/2}}.
	\end{equation}
	The two homogeneous solutions of $\mathcal D_\ell q=0$ are $\rho^{\ell+1}$ and $\rho^{-\ell}$, with Wronskian $-(2\ell+1)$. Variation of constants with both integration constants fixed at infinity, so that $q$ has neither a $\rho^{\ell+1}$ nor a $\rho^{-\ell}$ tail, gives, for sources decaying sufficiently rapidly at infinity,
	\begin{equation}
		q=\mathcal G_T\mathcal S[w],\qquad
		(\mathcal G_T S)(\rho)=\frac{\rho^{-\ell}\displaystyle\int_\rho^\infty
			u^{\ell+1}S(u)\,\dd u-\rho^{\ell+1}\displaystyle\int_\rho^\infty
			u^{-\ell}S(u)\,\dd u}{2\ell+1}.
		\label{eq:terminal-closure}
	\end{equation}
	In particular, $q$ at radius $\rho$ only depends on the source at larger radii. Differentiating twice yields $\mathcal D_\ell\mathcal G_T S=S$. Thus $q_0=\mathcal G_T[\mathcal S(w_0,p_0)]$ is determined by the compatible dynamical data. Compact support of $w_0,p_0$ need not imply vanishing $q_0$ near the horizon. For the transformed problem the source is exponentially decaying outside the initial-data support on the initial Laplace line, so the terminal integrals converge there. Their analytic continuation is part of the same domain prescription; the real-radius integrals are not separately imposed on a growing continued QNM profile.
	
	The original metric and multiplier reconstruction has a further freedom which must not be confused with changing $\mathcal G_T$. In dimensionful variables, a homogeneous solution
	\begin{equation}
		h(t,r)=c_+(t)r^{\ell+1}+c_-(t)r^{-\ell}
	\end{equation}
	of the $U$ equation changes the original fields by
	\begin{equation}
		\delta U=h,\qquad \delta W=\frac{h'}2-\frac{h}{r},\qquad
		\delta Q=\frac{\dot h}{2},\qquad
		\delta(\xi\lambda_V)=-\frac{\mu^2h}{2r^2}.
		\label{eq:domain-lift}
	\end{equation}
	The combinations $W^\I$, $Q^\I$ and $\xi\lambda_V^\I$ are unchanged. Consequently this lift does not shift a fixed reduced eigenfrequency. Additional conditions on the full metric or multiplier can restrict which reduced modes admit an admissible lift; a different inverse for $Q^\I$, by contrast, changes the reduced spectral problem itself. The exterior equations alone do not select the completion through the interior or any replacement for the stated terminal domain.
	
	\subsection{Analyticity and matching}
	\label{app:spectral-analyticity}
	
	For fixed $b>0$, take $k=k_{\rm I}=\ii\sqrt{b^2-\Omega^2}$ with the principal square root, so $\im k>0$ off the real threshold half-lines. The large-radius matrix is
	\begin{equation}
		A_\infty=\begin{pmatrix}
			0&1&0&0\\-k^2&0&0&0\\0&0&0&1\\0&-\ii\Omega&0&0
		\end{pmatrix},\qquad
		\det(\lambda I-A_\infty)=\lambda^2(\lambda^2+k^2).
		\label{eq:domain-Ainf}
	\end{equation}
	Moreover, $A-A_\infty=O(\rho^{-1/2})$, uniformly on compact frequency sets. On a small compact neighborhood not meeting the thresholds, choose $d>0$ such that $\im k\geq d$. The spectral projection $P_s$ onto the eigenvalue $\ii k$ is analytic locally, while $P_c=I-P_s$ contains the growing eigenvalue and the two-dimensional zero-eigenvalue block. For sufficiently large $R$, the equation
	\begin{align}
		Z(\rho)={}&e^{A_\infty(\rho-R)}c_s
		+\int_R^\rho e^{A_\infty(\rho-u)}P_s E(u)Z(u)\,\dd u\nonumber\\
		&-\int_\rho^\infty e^{A_\infty(\rho-u)}P_c E(u)Z(u)\,\dd u,
		\quad E=A-A_\infty,\quad P_s c_s=c_s,
		\label{eq:domain-volterra}
	\end{align}
	is a contraction in a norm with exponential weight $e^{d(\rho-R)/2}$. The zero block contributes at most a polynomial to the second kernel; the exponential weight makes its integral finite. Since $E$ becomes uniformly small as $R\to\infty$, the Neumann series converges uniformly and is analytic in $\Omega$. This constructs the unique one-dimensional strongly decaying subspace; its normalization can be chosen locally analytic and nonzero. The long-range powers and PG phase in Eq.~\eqref{eq:asympt} are compatible with this construction and do not create another cut inside this chart.
	
	At the horizon the three admissible columns are continued from the initial Laplace half-plane. Their Taylor recurrences are meromorphic in frequency: the coefficient determining the next $w$ coefficient at order $(\rho-1)^m$ is proportional to $(m+1)(m+2-2\ii\Omega)$. Exceptional values therefore require continuation of the subspace and removal of normalization singularities; arbitrary pointwise regularity at such a value can select a different subspace. The finite-radius propagation is analytic. These facts make the fixed-domain matching problem meromorphic locally on the QBS chart, with thresholds and genuine resolvent poles treated separately. They establish the absence of a compulsory negative-imaginary-axis branch cut there; they do not establish analyticity of the growing outgoing continuation on sheet~II.
	
	Let $H=(H_1,H_2,H_3)$ be a rank-three horizon basis and let $Z_{\rm out}$ span the selected infinity subspace. At a generic frequency
	\begin{equation}
		D=\det(Z_{\rm out},H_1,H_2,H_3)=0
		\quad\Longleftrightarrow\quad n^T Z_{\rm out}=0,
		\qquad n^T H=0,
		\label{eq:domain-matching}
	\end{equation}
	where $n$ is a nonzero covector annihilating the horizon subspace, transported by $n'=-A^Tn$. Then $n^TZ$ is independent of radius for every homogeneous solution. The transpose, rather than Hermitian conjugation, preserves holomorphic dependence on frequency. Abel's identity gives
	\begin{equation}
		D(\rho)=\mathcal C\,\frac{\rho^4}{(\rho-1)^2}
		e^{2\ii\Omega h(\rho)},\qquad
		h(\rho)=2\sqrt\rho+\ln\frac{\sqrt\rho-1}{\sqrt\rho+1},
		\label{eq:domain-Abel}
	\end{equation}
	with $\mathcal C$ independent of $\rho$. Hence changing a finite exterior matching point cannot change a zero of a properly normalized determinant.
	
	For a simple zero of the boundary matrix $M$ at $\Omega_*$, choose right and left null vectors $v_*$ and $u_*^T$. If $u_*^T M'(\Omega_*)v_*\ne0$, then
	\begin{equation}
		M^{-1}(\Omega)=
		\frac{v_*u_*^T}{(\Omega-\Omega_*)u_*^TM'(\Omega_*)v_*}+O(1).
		\label{eq:domain-residue}
	\end{equation}
	This is a pole of the inverse problem. Its contribution to one specified response is multiplied by $u_*^Tb(\Omega_*)$, which may vanish. Normalization poles of the chosen endpoint bases must be canceled before using this test, especially near an exceptional horizon frequency. None of these local statements proves an unrestricted convergent QNM expansion: the finite-contour identity in Sec.~\ref{sec:method} keeps the arc, cut and threshold contributions.
	
	\subsection{Scaled small-mass equations}
	\label{app:small-mass-domain}
	
	As $\mu\to0$, the QBS frequencies tend to $r_s\mu$ and their decay length at infinity grows as $r_s/(r_s\mu)^2$ (Sec.~\ref{sec:bound}), so that the QBS limit is singular in the original radius. The limit must be taken at fixed $(r_s\mu)^2\rho$, which gives a hydrogen-like problem far from the black hole. This far problem must then be connected to the region near the horizon, which supplies its inner boundary condition: this is the small-mass connection problem. To resolve it define
	\begin{equation}
		x=b^2\rho,\qquad
		w_o(x)=\widehat{w}(\rho),\qquad q_o(x)=b\widehat{q}(\rho),\qquad
		\lambda_{\rm sc}=\frac{\Omega^2-b^2}{b^4},\qquad
		\sigma=\frac{\Omega}{b}=\sqrt{1+b^2\lambda_{\rm sc}},
		\label{eq:domain-scaling}
	\end{equation}
	where the square root is chosen so that $\sigma\to1$. The homogeneous equations become exactly
	\begin{align}
		q_{o,xx}-\frac{L}{x^2}q_o
		&=-\ii\sigma\left(w_{o,x}+\frac{2w_o}{x}\right)
		-\frac{a b^2}{x^{5/2}}w_o,\label{eq:domain-scaled-Q}\\
		0={}&\left(1-\frac{b^2}{x}\right)w_{o,xx}
		+\left(-\frac2x-\frac{2\ii\sigma}{\sqrt{x}}
		+\frac{4b^2}{x^2}\right)w_{o,x}\nonumber\\
		&+\left(\lambda_{\rm sc}+\frac{\ii\sigma}{2x^{3/2}}
		-\frac{a}{x^2}-\frac{4b^2}{x^3}\right)w_o
		-\frac3{x^{3/2}}q_{o,x}+\frac{15}{4x^{5/2}}q_o.
		\label{eq:domain-scaled-W}
	\end{align}
	Taking $b\to0^+$ at fixed $x>0$ and finite $\lambda_{\rm sc}$ gives a nontrivial limiting differential system. It retains a spectral parameter and is not the original system with $\mu=0$ at fixed $\rho$. The horizon moves to $x_h=b^2\to0$; its limiting boundary condition must be inherited by matching, rather than imposed as regularity at a new center.
	
	For a first-order version set
	\begin{equation}
		X=\frac4{\sqrt{x}},\qquad s=\ln X,\qquad
		V=\frac{2q_o}{\sqrt{x}},\qquad
		Z_o=(w_o,\partial_s w_o,V,\partial_sV)^T.
	\end{equation}
	Then the limiting equation is
	\begin{equation}
		\partial_sZ_o=A_0Z_o,\qquad
		A_0=\begin{pmatrix}
			0&1&0&0\\
			4a-8\ii/X-1024\lambda_{\rm sc}/X^4&-6-16\ii/X&-9/2&-3\\
			0&0&0&1\\
			-64\ii/X&16\ii/X&4L+1&0
		\end{pmatrix}.
		\label{eq:domain-A0}
	\end{equation}
	The outgoing column is selected at $x\to\infty$ by the continuation of spatial decay, with $\kappa^2=\lambda_{\rm sc}$ and $\im\kappa>0$:
	\begin{equation}
		w_o\propto e^{\ii\kappa x+2\ii\sqrt{x}}
		x^{1+\ii/(2\kappa)}[1+O(x^{-1/2})],\qquad
		\frac{q_o}{w_o}\longrightarrow-\frac1\kappa.
		\label{eq:domain-scaled-out}
	\end{equation}
	The independent algebraic columns are excluded by the inherited terminal domain.
	
	\subsection{The inherited inner covector}
	\label{app:small-mass-matching}
	
	The limiting covector satisfies $\partial_s n_0=-A_0^Tn_0$. Its condition at $z=X^{-1}\to0$ follows from the regular-horizon subspace of the inner problem. Indeed, put $\alpha=b/2$ and $x_{\rm in}=2/\sqrt\rho$, so $x_{\rm in}=\alpha X$ and $V=x_{\rm in}q$. Thus the inner and outer state vectors use the same field scaling and logarithmic derivative. At $b=\Omega=0$, the large-radius inner matrix tends to the constant matrix $A_{\infty,0}=\lim_{X\to\infty}A_0$. Its four exponents are
	\begin{equation}
		2\ell-2,\quad -2\ell-4,\quad 2\ell+1,\quad -2\ell-1,
	\end{equation}
	and the left eigenvector at the largest exponent $\nu=2\ell+1$ is $b_0=(0,0,\nu,1)^T$.
	
	Let $n_h$ annihilate the three-dimensional static horizon-regular subspace. Its leading large-radius coefficient along $x_{\rm in}^{-\nu}b_0$ is nonzero. To see this, consider the static GR solution which decays at infinity. The reconstruction in Appendix~\ref{app:GR} gives $\chi\sim r^{-\ell}$ and $(W^\I,x_{\rm in}Q^\I)\sim r^{-\ell-1/2}$, hence $Z_{\rm dec}\sim x_{\rm in}^{\nu}v_\nu$ with $b_0^Tv_\nu\ne0$. It cannot also be regular at the horizon: the static Regge--Wheeler equation implies
	\begin{equation}
		\int_{r_s}^{\infty}\left[f(\chi')^2+
		\left(\frac{L}{r^2}-\frac{3r_s}{r^3}\right)\chi^2\right]\dd r
		=\left[f\chi\chi'\right]_{r_s}^{\infty}=0
	\end{equation}
	for a real, regular-horizon decaying solution, forcing $\chi=0$ for $\ell\geq2$. Therefore $n_h^TZ_{\rm dec}\ne0$, which forces the stated nonzero leading covector coefficient. Writing $n_h\sim c x_{\rm in}^{-\nu}b_0$ with $c\ne0$, the leading matching term obeys $(\alpha^\nu/c)n_h(\alpha X)\sim X^{-\nu}b_0$. Matching through $1\ll\rho\ll b^{-2}$ therefore gives
	\begin{equation}
		n_0(z)\sim z^{2\ell+1}
		\begin{pmatrix}0\\0\\2\ell+1\\1\end{pmatrix},
		\qquad z\to0.
		\label{eq:domain-n0}
	\end{equation}
	This is a condition inherited from the horizon, not an arbitrary choice of a Frobenius solution of the outer equation.
	
	For direct computation write $A_0=A_{\infty,0}+z A_1+z^4A_4$ and $n_0=z^\nu\sum_{j\geq0}c_jz^j$, with $c_0=b_0$ and $c_j=0$ for $j<0$. The endpoint series is determined recursively by
	\begin{equation}
		[ (\nu+j)I-A_{\infty,0}^T]c_j
		=A_1^Tc_{j-1}+A_4^Tc_{j-4},\qquad j\geq1.
		\label{eq:domain-n0-recursion}
	\end{equation}
	The matrix is invertible for every $j\geq1$, since $\nu$ is the largest of the four exponents. The limiting connection function is consequently
	\begin{equation}
		D_0(\lambda_{\rm sc})=n_0^T Z_o^{\rm out},\qquad
		\partial_sD_0=0,
		\label{eq:domain-D0}
	\end{equation}
	up to a nonzero normalization. It can be evaluated at any common finite matching point. Its zeros determine the fixed-level limiting spectrum; Eq.~\eqref{eq:eta} then gives
	\begin{equation}
		\lambda_{{\rm sc},n}^{(0)}=-\frac{1}{4(\eta_n^{(0)})^2},\qquad
		C_n=\frac12\im\lambda_{{\rm sc},n}^{(0)}.
		\label{eq:domain-eta-conversion}
	\end{equation}
	The finite-mass relation is $\lambda_{\rm sc}=-1/(4\eta^2)+b^2/(64\eta^4)$. This construction identifies the leading limiting operator, its two endpoint subspaces and the conversion to the quantities plotted in Sec.~\ref{sec:bound}. The higher-order error estimate in Eq.~\eqref{eq:ladder} is used at fixed level, consistently with the numerical small-mass sequences. The leading matching argument alone does not provide a uniform remainder on the full radial half-line or an interchange of the small-mass and large-level limits.

	\bibliographystyle{bibli_style}
	\bibliography{main}

\providecommand{\href}[2]{#2}\begingroup\raggedright\begin{thebibliography}{10}

\bibitem{LIGOScientific:2016aoc}
{\scshape LIGO Scientific, Virgo} collaboration, \textit{{Observation of
  Gravitational Waves from a Binary Black Hole Merger}},
  \href{https://doi.org/10.1103/PhysRevLett.116.061102}{\textit{Phys. Rev.
  Lett.} {\bfseries 116} (2016) 061102}
  [\href{https://arxiv.org/abs/1602.03837}{{\ttfamily 1602.03837}}].

\bibitem{LIGOScientific:2026wfs}
{\scshape LIGO Scientific, VIRGO, KAGRA} collaboration, \textit{{GWTC-5.0:
  Observations from the Second Part of the Fourth LIGO-Virgo-KAGRA Observing
  Run and Updates to the Gravitational-Wave Transient Catalog}},
  \href{https://arxiv.org/abs/2605.27225}{{\ttfamily 2605.27225}}.

\bibitem{LIGOScientific:2026oim}
{\scshape LIGO Scientific, VIRGO, KAGRA} collaboration, \textit{{GWTC-5.0:
  Tests of General Relativity}},
  \href{https://arxiv.org/abs/2607.19293}{{\ttfamily 2607.19293}}.

\bibitem{Nollert:1999ji}
H.-P.~Nollert, \textit{{Quasinormal modes: the characteristic `sound' of black
  holes and neutron stars}},
  \href{https://doi.org/10.1088/0264-9381/16/12/201}{\textit{Class. Quant.
  Grav.} {\bfseries 16} (1999) R159}.

\bibitem{Berti:2009kk}
E.~Berti, V.~Cardoso and A.O.~Starinets, \textit{{Quasinormal modes of black
  holes and black branes}},
  \href{https://doi.org/10.1088/0264-9381/26/16/163001}{\textit{Class. Quant.
  Grav.} {\bfseries 26} (2009) 163001}
  [\href{https://arxiv.org/abs/0905.2975}{{\ttfamily 0905.2975}}].

\bibitem{Berti:2025hly}
E.~Berti et~al., \textit{{Black hole spectroscopy: from theory to experiment}},
  \href{https://doi.org/10.1088/1361-6382/ae59e2}{\textit{Class. Quant. Grav.}
  {\bfseries 43} (2026) 123001}
  [\href{https://arxiv.org/abs/2505.23895}{{\ttfamily 2505.23895}}].

\bibitem{LIGOScientific:2025wao}
{\scshape LIGO Scientific, Virgo, KAGRA} collaboration, \textit{{Black Hole
  Spectroscopy and Tests of General Relativity with GW250114}},
  \href{https://doi.org/10.1103/6c61-fm1n}{\textit{Phys. Rev. Lett.} {\bfseries
  136} (2026) 041403} [\href{https://arxiv.org/abs/2509.08099}{{\ttfamily
  2509.08099}}].

\bibitem{Berti:2015itd}
E.~Berti et~al., \textit{{Testing General Relativity with Present and Future
  Astrophysical Observations}},
  \href{https://doi.org/10.1088/0264-9381/32/24/243001}{\textit{Class. Quant.
  Grav.} {\bfseries 32} (2015) 243001}
  [\href{https://arxiv.org/abs/1501.07274}{{\ttfamily 1501.07274}}].

\bibitem{Blazquez-Salcedo:2016enn}
J.L.~Bl{\'a}zquez-Salcedo, C.F.B.~Macedo, V.~Cardoso, V.~Ferrari, L.~Gualtieri,
  F.S.~Khoo et~al., \textit{{Perturbed black holes in
  Einstein-dilaton-Gauss-Bonnet gravity: Stability, ringdown, and
  gravitational-wave emission}},
  \href{https://doi.org/10.1103/PhysRevD.94.104024}{\textit{Phys. Rev. D}
  {\bfseries 94} (2016) 104024}
  [\href{https://arxiv.org/abs/1609.01286}{{\ttfamily 1609.01286}}].

\bibitem{Cardoso:2019mqo}
V.~Cardoso, M.~Kimura, A.~Maselli, E.~Berti, C.F.B.~Macedo and R.~McManus,
  \textit{{Parametrized black hole quasinormal ringdown: Decoupled equations
  for nonrotating black holes}},
  \href{https://doi.org/10.1103/PhysRevD.99.104077}{\textit{Phys. Rev. D}
  {\bfseries 99} (2019) 104077}
  [\href{https://arxiv.org/abs/1901.01265}{{\ttfamily 1901.01265}}].

\bibitem{McManus:2019ulj}
R.~McManus, E.~Berti, C.F.B.~Macedo, M.~Kimura, A.~Maselli and V.~Cardoso,
  \textit{{Parametrized black hole quasinormal ringdown. II. Coupled equations
  and quadratic corrections for nonrotating black holes}},
  \href{https://doi.org/10.1103/PhysRevD.100.044061}{\textit{Phys. Rev. D}
  {\bfseries 100} (2019) 044061}
  [\href{https://arxiv.org/abs/1906.05155}{{\ttfamily 1906.05155}}].

\bibitem{Roussille:2022vfa}
H.~Roussille, \textit{{Black hole perturbations in modified gravity theories}},
  Ph.D. thesis, Diderot U., Paris, 2022.
\newblock \href{https://arxiv.org/abs/2211.01103}{{\ttfamily 2211.01103}}.

\bibitem{Pierini:2023btw}
L.~Pierini, \textit{{Quasinormal modes of black holes in Einstein-dilaton
  Gauss-Bonnet gravity}}, Ph.D. thesis, Rome U., 2023.

\bibitem{Franchini:2023eda}
N.~Franchini and S.H.~V{\"o}lkel, \textit{{Testing General Relativity with
  Black Hole Quasi-normal Modes}},  in \textit{{Recent Progress on Gravity
  Tests: Challenges and Future Perspectives}}, C.~Bambi and
  A.~C{\'a}rdenas-Avenda{\~n}o, eds., (Singapore), pp.~361--416, Springer
  (2024), \href{https://doi.org/10.1007/978-981-97-2871-8_9}{DOI}
  [\href{https://arxiv.org/abs/2305.01696}{{\ttfamily 2305.01696}}].

\bibitem{deRham:2014zqa}
C.~de~Rham, \textit{{Massive Gravity}},
  \href{https://doi.org/10.12942/lrr-2014-7}{\textit{Living Rev. Rel.}
  {\bfseries 17} (2014) 7} [\href{https://arxiv.org/abs/1401.4173}{{\ttfamily
  1401.4173}}].

\bibitem{Fierz:1939ix}
M.~Fierz and W.~Pauli, \textit{{On relativistic wave equations for particles of
  arbitrary spin in an electromagnetic field}},
  \href{https://doi.org/10.1098/rspa.1939.0140}{\textit{Proc. Roy. Soc. Lond.
  A} {\bfseries 173} (1939) 211}.

\bibitem{vanDam:1970vg}
H.~van Dam and M.J.G.~Veltman, \textit{{Massive and massless Yang-Mills and
  gravitational fields}},
  \href{https://doi.org/10.1016/0550-3213(70)90416-5}{\textit{Nucl. Phys. B}
  {\bfseries 22} (1970) 397}.

\bibitem{Zakharov:1970cc}
V.I.~Zakharov, \textit{{Linearized gravitation theory and the graviton mass}},
  {\textit{JETP Lett.} {\bfseries 12} (1970) 312}.

\bibitem{Boulware:1972yco}
D.G.~Boulware and S.~Deser, \textit{{Can gravitation have a finite range?}},
  \href{https://doi.org/10.1103/PhysRevD.6.3368}{\textit{Phys. Rev. D}
  {\bfseries 6} (1972) 3368}.

\bibitem{deRham:2010ik}
C.~de~Rham and G.~Gabadadze, \textit{{Generalization of the Fierz-Pauli
  Action}}, \href{https://doi.org/10.1103/PhysRevD.82.044020}{\textit{Phys.
  Rev. D} {\bfseries 82} (2010) 044020}
  [\href{https://arxiv.org/abs/1007.0443}{{\ttfamily 1007.0443}}].

\bibitem{deRham:2010kj}
C.~de~Rham, G.~Gabadadze and A.J.~Tolley, \textit{{Resummation of Massive
  Gravity}},
  \href{https://doi.org/10.1103/PhysRevLett.106.231101}{\textit{Phys. Rev.
  Lett.} {\bfseries 106} (2011) 231101}
  [\href{https://arxiv.org/abs/1011.1232}{{\ttfamily 1011.1232}}].

\bibitem{Hassan:2011hr}
S.F.~Hassan and R.A.~Rosen, \textit{{Resolving the Ghost Problem in non-Linear
  Massive Gravity}},
  \href{https://doi.org/10.1103/PhysRevLett.108.041101}{\textit{Phys. Rev.
  Lett.} {\bfseries 108} (2012) 041101}
  [\href{https://arxiv.org/abs/1106.3344}{{\ttfamily 1106.3344}}].

\bibitem{Hassan:2011zd}
S.F.~Hassan and R.A.~Rosen, \textit{{Bimetric Gravity from Ghost-free Massive
  Gravity}}, \href{https://doi.org/10.1007/JHEP02(2012)126}{\textit{JHEP}
  {\bfseries 02} (2012) 126} [\href{https://arxiv.org/abs/1109.3515}{{\ttfamily
  1109.3515}}].

\bibitem{Hinterbichler:2011tt}
K.~Hinterbichler, \textit{{Theoretical Aspects of Massive Gravity}},
  \href{https://doi.org/10.1103/RevModPhys.84.671}{\textit{Rev. Mod. Phys.}
  {\bfseries 84} (2012) 671} [\href{https://arxiv.org/abs/1105.3735}{{\ttfamily
  1105.3735}}].

\bibitem{DeFelice:2012mx}
A.~De~Felice, A.E.~Gumrukcuoglu and S.~Mukohyama, \textit{{Massive gravity:
  nonlinear instability of the homogeneous and isotropic universe}},
  \href{https://doi.org/10.1103/PhysRevLett.109.171101}{\textit{Phys. Rev.
  Lett.} {\bfseries 109} (2012) 171101}
  [\href{https://arxiv.org/abs/1206.2080}{{\ttfamily 1206.2080}}].

\bibitem{Rubakov:2004eb}
V.A.~Rubakov, \textit{{Lorentz-violating graviton masses: Getting around
  ghosts, low strong coupling scale and VDVZ discontinuity}},
  \href{https://arxiv.org/abs/hep-th/0407104}{{\ttfamily hep-th/0407104}}.

\bibitem{Dubovsky:2004sg}
S.L.~Dubovsky, \textit{{Phases of massive gravity}},
  \href{https://doi.org/10.1088/1126-6708/2004/10/076}{\textit{JHEP} {\bfseries
  10} (2004) 076} [\href{https://arxiv.org/abs/hep-th/0409124}{{\ttfamily
  hep-th/0409124}}].

\bibitem{DeFelice:2015hla}
A.~De~Felice and S.~Mukohyama, \textit{{Minimal theory of massive gravity}},
  \href{https://doi.org/10.1016/j.physletb.2015.11.050}{\textit{Phys. Lett. B}
  {\bfseries 752} (2016) 302}
  [\href{https://arxiv.org/abs/1506.01594}{{\ttfamily 1506.01594}}].

\bibitem{DeFelice:2015moy}
A.~De~Felice and S.~Mukohyama, \textit{{Phenomenology in minimal theory of
  massive gravity}},
  \href{https://doi.org/10.1088/1475-7516/2016/04/028}{\textit{JCAP} {\bfseries
  04} (2016) 028} [\href{https://arxiv.org/abs/1512.04008}{{\ttfamily
  1512.04008}}].

\bibitem{DeFelice:2016ufg}
A.~De~Felice and S.~Mukohyama, \textit{{Graviton mass might reduce tension
  between early and late time cosmological data}},
  \href{https://doi.org/10.1103/PhysRevLett.118.091104}{\textit{Phys. Rev.
  Lett.} {\bfseries 118} (2017) 091104}
  [\href{https://arxiv.org/abs/1607.03368}{{\ttfamily 1607.03368}}].

\bibitem{DeFelice:2020ecp}
A.~De~Felice, F.~Larrouturou, S.~Mukohyama and M.~Oliosi, \textit{{Minimal
  Theory of Bigravity: construction and cosmology}},
  \href{https://doi.org/10.1088/1475-7516/2021/04/015}{\textit{JCAP} {\bfseries
  04} (2021) 015} [\href{https://arxiv.org/abs/2012.01073}{{\ttfamily
  2012.01073}}].

\bibitem{deRham:2016nuf}
C.~de~Rham, J.T.~Deskins, A.J.~Tolley and S.-Y.~Zhou, \textit{{Graviton Mass
  Bounds}}, \href{https://doi.org/10.1103/RevModPhys.89.025004}{\textit{Rev.
  Mod. Phys.} {\bfseries 89} (2017) 025004}
  [\href{https://arxiv.org/abs/1606.08462}{{\ttfamily 1606.08462}}].

\bibitem{LIGOScientific:2026fcf}
{\scshape LIGO Scientific, VIRGO, KAGRA} collaboration, \textit{{GWTC-4.0:
  Tests of General Relativity. II. Parameterized Tests}},
  \href{https://arxiv.org/abs/2603.19020}{{\ttfamily 2603.19020}}.

\bibitem{Detweiler:1980uk}
S.L.~Detweiler, \textit{{Klein-Gordon equation and rotating black holes}},
  \href{https://doi.org/10.1103/PhysRevD.22.2323}{\textit{Phys. Rev. D}
  {\bfseries 22} (1980) 2323}.

\bibitem{Dolan:2012yt}
S.R.~Dolan, \textit{{Superradiant instabilities of rotating black holes in the
  time domain}},
  \href{https://doi.org/10.1103/PhysRevD.87.124026}{\textit{Phys. Rev. D}
  {\bfseries 87} (2013) 124026}
  [\href{https://arxiv.org/abs/1212.1477}{{\ttfamily 1212.1477}}].

\bibitem{Brito:2015oca}
R.~Brito, V.~Cardoso and P.~Pani, \textit{{Superradiance}: {New Frontiers in
  Black Hole Physics}},
  \href{https://doi.org/10.1007/978-3-319-19000-6}{\textit{Lect. Notes Phys.}
  {\bfseries 906} (2015) 1} [\href{https://arxiv.org/abs/1501.06570}{{\ttfamily
  1501.06570}}].

\bibitem{Decanini:2014kha}
Y.~Decanini, A.~Folacci and M.~Ould El~Hadj, \textit{{Giant black hole ringings
  induced by massive gravity}},
  \href{https://arxiv.org/abs/1401.0321}{{\ttfamily 1401.0321}}.

\bibitem{Decanini:2016ifm}
Y.~D{\'e}canini, A.~Folacci and M.~Ould El~Hadj, \textit{{Waveforms in massive
  gravity and neutralization of giant black hole ringings}},
  \href{https://doi.org/10.1103/PhysRevD.93.124027}{\textit{Phys. Rev. D}
  {\bfseries 93} (2016) 124027}
  [\href{https://arxiv.org/abs/1602.03460}{{\ttfamily 1602.03460}}].

\bibitem{Decanini:2015yba}
Y.~Decanini, A.~Folacci and M.~Ould El~Hadj, \textit{{Waveforms produced by a
  scalar point particle plunging into a Schwarzschild black hole: Excitation of
  quasinormal modes and quasibound states}},
  \href{https://doi.org/10.1103/PhysRevD.92.024057}{\textit{Phys. Rev. D}
  {\bfseries 92} (2015) 024057}
  [\href{https://arxiv.org/abs/1506.09133}{{\ttfamily 1506.09133}}].

\bibitem{OuldElHadj:2024psw}
M.~Ould El~Hadj, \textit{{Gravitational waves in massive gravity: Waveforms
  generated by a particle plunging into a black hole and the excitation of
  quasinormal modes and quasibound states}},
  \href{https://doi.org/10.1103/PhysRevD.111.044055}{\textit{Phys. Rev. D}
  {\bfseries 111} (2025) 044055}
  [\href{https://arxiv.org/abs/2411.16538}{{\ttfamily 2411.16538}}].

\bibitem{DeFelice:2018ewo}
A.~De~Felice, D.~Langlois, S.~Mukohyama, K.~Noui and A.~Wang,
  \textit{{Generalized instantaneous modes in higher-order scalar-tensor
  theories}}, \href{https://doi.org/10.1103/PhysRevD.98.084024}{\textit{Phys.
  Rev. D} {\bfseries 98} (2018) 084024}
  [\href{https://arxiv.org/abs/1803.06241}{{\ttfamily 1803.06241}}].

\bibitem{Minamitsuji:2023lvi}
M.~Minamitsuji, A.~De~Felice, S.~Mukohyama and M.~Oliosi,
  \textit{{Gravitational collapse and odd-parity black hole perturbations in
  minimal theory of bigravity}},
  \href{https://doi.org/10.1103/PhysRevD.107.064070}{\textit{Phys. Rev. D}
  {\bfseries 107} (2023) 064070}
  [\href{https://arxiv.org/abs/2301.00498}{{\ttfamily 2301.00498}}].

\bibitem{Minamitsuji:2024kuo}
M.~Minamitsuji, S.~Mukohyama and M.~Oliosi, \textit{{Even-parity black hole
  perturbations in minimal theory of bigravity}},
  \href{https://doi.org/10.1103/PhysRevD.110.044068}{\textit{Phys. Rev. D}
  {\bfseries 110} (2024) 044068}
  [\href{https://arxiv.org/abs/2407.01113}{{\ttfamily 2407.01113}}].

\bibitem{Kodama:2013rea}
H.~Kodama and I.~Arraut, \textit{{Stability of the Schwarzschild{\textendash}de
  Sitter black hole in the dRGT massive gravity theory}},
  \href{https://doi.org/10.1093/ptep/ptu016}{\textit{PTEP} {\bfseries 2014}
  (2014) 023E02} [\href{https://arxiv.org/abs/1312.0370}{{\ttfamily
  1312.0370}}].

\bibitem{Roussille:2024xwr}
H.~Roussille and F.~Larrouturou, \textit{{Gravitational ringdown in the minimal
  theory of massive gravity}},
  \href{https://doi.org/10.1103/PhysRevD.110.064069}{\textit{Phys. Rev. D}
  {\bfseries 110} (2024) 064069}
  [\href{https://arxiv.org/abs/2407.07792}{{\ttfamily 2407.07792}}].

\bibitem{Langlois:2021xzq}
D.~Langlois, K.~Noui and H.~Roussille, \textit{{Asymptotics of linear
  differential systems and application to quasinormal modes of nonrotating
  black holes}},
  \href{https://doi.org/10.1103/PhysRevD.104.124043}{\textit{Phys. Rev. D}
  {\bfseries 104} (2021) 124043}
  [\href{https://arxiv.org/abs/2103.14744}{{\ttfamily 2103.14744}}].

\bibitem{Roussille:2023sdr}
H.~Roussille, D.~Langlois and K.~Noui, \textit{{Numerical computation of
  quasinormal modes in the first-order approach to black hole perturbations in
  modified gravity}},
  \href{https://doi.org/10.1088/1475-7516/2024/01/054}{\textit{JCAP} {\bfseries
  01} (2024) 054} [\href{https://arxiv.org/abs/2312.11986}{{\ttfamily
  2312.11986}}].

\bibitem{DeFelice:2021hps}
A.~De~Felice, S.~Mukohyama and K.~Takahashi, \textit{{Nonlinear definition of
  the shadowy mode in higher-order scalar-tensor theories}},
  \href{https://doi.org/10.1088/1475-7516/2021/12/020}{\textit{JCAP} {\bfseries
  12} (2021) 020} [\href{https://arxiv.org/abs/2110.03194}{{\ttfamily
  2110.03194}}].

\bibitem{Rosa:2011my}
J.G.~Rosa and S.R.~Dolan, \textit{{Massive vector fields on the Schwarzschild
  spacetime: quasi-normal modes and bound states}},
  \href{https://doi.org/10.1103/PhysRevD.85.044043}{\textit{Phys. Rev. D}
  {\bfseries 85} (2012) 044043}
  [\href{https://arxiv.org/abs/1110.4494}{{\ttfamily 1110.4494}}].

\bibitem{Brito:2013wya}
R.~Brito, V.~Cardoso and P.~Pani, \textit{{Massive spin-2 fields on black hole
  spacetimes: Instability of the Schwarzschild and Kerr solutions and bounds on
  the graviton mass}},
  \href{https://doi.org/10.1103/PhysRevD.88.023514}{\textit{Phys. Rev. D}
  {\bfseries 88} (2013) 023514}
  [\href{https://arxiv.org/abs/1304.6725}{{\ttfamily 1304.6725}}].

\bibitem{Babichev:2013una}
E.~Babichev and A.~Fabbri, \textit{{Instability of black holes in massive
  gravity}},
  \href{https://doi.org/10.1088/0264-9381/30/15/152001}{\textit{Class. Quant.
  Grav.} {\bfseries 30} (2013) 152001}
  [\href{https://arxiv.org/abs/1304.5992}{{\ttfamily 1304.5992}}].

\bibitem{DeFelice:2018vza}
A.~De~Felice, F.~Larrouturou, S.~Mukohyama and M.~Oliosi, \textit{{Black holes
  and stars in the minimal theory of massive gravity}},
  \href{https://doi.org/10.1103/PhysRevD.98.104031}{\textit{Phys. Rev. D}
  {\bfseries 98} (2018) 104031}
  [\href{https://arxiv.org/abs/1808.01403}{{\ttfamily 1808.01403}}].

\bibitem{Regge:1957td}
T.~Regge and J.A.~Wheeler, \textit{{Stability of a Schwarzschild singularity}},
  \href{https://doi.org/10.1103/PhysRev.108.1063}{\textit{Phys. Rev.}
  {\bfseries 108} (1957) 1063}.

\bibitem{Leaver:1986gd}
E.W.~Leaver, \textit{{Spectral decomposition of the perturbation response of
  the Schwarzschild geometry}},
  \href{https://doi.org/10.1103/PhysRevD.34.384}{\textit{Phys. Rev. D}
  {\bfseries 34} (1986) 384}.

\bibitem{Nollert:1992ifk}
H.-P.~Nollert and B.G.~Schmidt, \textit{{Quasinormal modes of Schwarzschild
  black holes: Defined and calculated via Laplace transformation}},
  \href{https://doi.org/10.1103/PhysRevD.45.2617}{\textit{Phys. Rev. D}
  {\bfseries 45} (1992) 2617}.

\bibitem{Andersson:1996cm}
N.~Andersson, \textit{{Evolving test fields in a black hole geometry}},
  \href{https://doi.org/10.1103/PhysRevD.55.468}{\textit{Phys. Rev. D}
  {\bfseries 55} (1997) 468}
  [\href{https://arxiv.org/abs/gr-qc/9607064}{{\ttfamily gr-qc/9607064}}].

\bibitem{Ching:1994bd}
E.S.C.~Ching, P.T.~Leung, W.M.~Suen and K.~Young, \textit{{Late time tail of
  wave propagation on curved space-time}},
  \href{https://doi.org/10.1103/PhysRevLett.74.2414}{\textit{Phys. Rev. Lett.}
  {\bfseries 74} (1995) 2414}
  [\href{https://arxiv.org/abs/gr-qc/9410044}{{\ttfamily gr-qc/9410044}}].

\bibitem{Ching:1998mxl}
E.S.C.~Ching, P.T.~Leung, A.~Maassen van~den Brink, W.M.~Suen, S.S.~Tong and
  K.~Young, \textit{{Quasinormal-mode expansion for waves in open systems}},
  \href{https://doi.org/10.1103/RevModPhys.70.1545}{\textit{Rev. Mod. Phys.}
  {\bfseries 70} (1998) 1545}
  [\href{https://arxiv.org/abs/gr-qc/9904017}{{\ttfamily gr-qc/9904017}}].

\bibitem{Damour:1976kh}
T.~Damour, N.~Deruelle and R.~Ruffini, \textit{{On Quantum Resonances in
  Stationary Geometries}},
  \href{https://doi.org/10.1007/BF02725534}{\textit{Lett. Nuovo Cim.}
  {\bfseries 15} (1976) 257}.

\bibitem{Zouros:1979iw}
T.J.M.~Zouros and D.M.~Eardley, \textit{{Instabilities of massive scalar
  perturbations of a rotating black hole}},
  \href{https://doi.org/10.1016/0003-4916(79)90237-9}{\textit{Annals Phys.}
  {\bfseries 118} (1979) 139}.

\bibitem{Furuhashi:2004jk}
H.~Furuhashi and Y.~Nambu, \textit{{Instability of massive scalar fields in
  Kerr-Newman space-time}},
  \href{https://doi.org/10.1143/PTP.112.983}{\textit{Prog. Theor. Phys.}
  {\bfseries 112} (2004) 983}
  [\href{https://arxiv.org/abs/gr-qc/0402037}{{\ttfamily gr-qc/0402037}}].

\bibitem{Ohashi:2004wr}
A.~Ohashi and M.-a.~Sakagami, \textit{{Massive quasi-normal mode}},
  \href{https://doi.org/10.1088/0264-9381/21/16/010}{\textit{Class. Quant.
  Grav.} {\bfseries 21} (2004) 3973}
  [\href{https://arxiv.org/abs/gr-qc/0407009}{{\ttfamily gr-qc/0407009}}].

\bibitem{Konoplya:2004wg}
R.A.~Konoplya and A.V.~Zhidenko, \textit{{Decay of massive scalar field in a
  Schwarzschild background}},
  \href{https://doi.org/10.1016/j.physletb.2005.01.078}{\textit{Phys. Lett. B}
  {\bfseries 609} (2005) 377}
  [\href{https://arxiv.org/abs/gr-qc/0411059}{{\ttfamily gr-qc/0411059}}].

\bibitem{Brito:2020lup}
R.~Brito, S.~Grillo and P.~Pani, \textit{{Black Hole Superradiant Instability
  from Ultralight Spin-2 Fields}},
  \href{https://doi.org/10.1103/PhysRevLett.124.211101}{\textit{Phys. Rev.
  Lett.} {\bfseries 124} (2020) 211101}
  [\href{https://arxiv.org/abs/2002.04055}{{\ttfamily 2002.04055}}].

\bibitem{Fujita:2019tov}
T.~Fujita, S.~Mizuno and S.~Mukohyama, \textit{{Primordial Tensor
  Non-Gaussianity from Massive Gravity}},
  \href{https://doi.org/10.1088/1475-7516/2020/01/023}{\textit{JCAP} {\bfseries
  01} (2020) 023} [\href{https://arxiv.org/abs/1909.07563}{{\ttfamily
  1909.07563}}].

\bibitem{Taylor:1972pty}
J.R.~Taylor, \textit{{Scattering Theory: The Quantum Theory of Nonrelativistic
  Collisions}}, John Wiley {\&} Sons, Inc., New York (1972).

\bibitem{Leaver:1985ax}
E.W.~Leaver, \textit{{An Analytic representation for the quasi normal modes of
  Kerr black holes}},
  \href{https://doi.org/10.1098/rspa.1985.0119}{\textit{Proc. Roy. Soc. Lond.
  A} {\bfseries 402} (1985) 285}.

\bibitem{Dolan:2007mj}
S.R.~Dolan, \textit{{Instability of the massive Klein-Gordon field on the Kerr
  spacetime}}, \href{https://doi.org/10.1103/PhysRevD.76.084001}{\textit{Phys.
  Rev. D} {\bfseries 76} (2007) 084001}
  [\href{https://arxiv.org/abs/0705.2880}{{\ttfamily 0705.2880}}].

\bibitem{Chandrasekhar:1984mgh}
S.~Chandrasekhar, \textit{{On algebraically special perturbations of black
  holes}}, \href{https://doi.org/10.1098/rspa.1984.0021}{\textit{Proc. Roy.
  Soc. Lond. A} {\bfseries 392} (1984) 1}.

\bibitem{MaassenvandenBrink:2000iwh}
A.~Maassen van~den Brink, \textit{{Analytic treatment of black hole
  gravitational waves at the algebraically special frequency}},
  \href{https://doi.org/10.1103/PhysRevD.62.064009}{\textit{Phys. Rev. D}
  {\bfseries 62} (2000) 064009}
  [\href{https://arxiv.org/abs/gr-qc/0001032}{{\ttfamily gr-qc/0001032}}].

\bibitem{Carr:2020gox}
B.~Carr, K.~Kohri, Y.~Sendouda and J.~Yokoyama, \textit{{Constraints on
  primordial black holes}},
  \href{https://doi.org/10.1088/1361-6633/ac1e31}{\textit{Rept. Prog. Phys.}
  {\bfseries 84} (2021) 116902}
  [\href{https://arxiv.org/abs/2002.12778}{{\ttfamily 2002.12778}}].

\bibitem{Zhang2024}
H.~Zhang, M.~Bureau, M.D.~Smith, M.~Cappellari, T.A.~Davis, P.~Dominiak et~al.,
  \textit{{WISDOM Project -- XIX. Figures of merit for supermassive black hole
  mass measurements using molecular gas and/or megamaser kinematics}},
  \href{https://doi.org/10.1093/mnras/stae1106}{\textit{Mon. Not. Roy. Astron.
  Soc.} {\bfseries 530} (2024) 3240}.

\bibitem{Hod:1998ra}
S.~Hod and T.~Piran, \textit{{Late time tails in gravitational collapse of a
  selfinteracting (massive) scalar field and decay of a selfinteracting scalar
  hair}}, \href{https://doi.org/10.1103/PhysRevD.58.044018}{\textit{Phys. Rev.
  D} {\bfseries 58} (1998) 044018}
  [\href{https://arxiv.org/abs/gr-qc/9801059}{{\ttfamily gr-qc/9801059}}].

\bibitem{Koyama:2001ee}
H.~Koyama and A.~Tomimatsu, \textit{{Asymptotic tails of massive scalar fields
  in Schwarzschild background}},
  \href{https://doi.org/10.1103/PhysRevD.64.044014}{\textit{Phys. Rev. D}
  {\bfseries 64} (2001) 044014}
  [\href{https://arxiv.org/abs/gr-qc/0103086}{{\ttfamily gr-qc/0103086}}].

\bibitem{Burko:2004jn}
L.M.~Burko and G.~Khanna, \textit{{Universality of massive scalar field late
  time tails in black hole space-times}},
  \href{https://doi.org/10.1103/PhysRevD.70.044018}{\textit{Phys. Rev. D}
  {\bfseries 70} (2004) 044018}
  [\href{https://arxiv.org/abs/gr-qc/0403018}{{\ttfamily gr-qc/0403018}}].

\end{thebibliography}\endgroup
	
\end{document}